\documentclass[reprint,amsmath,amssymb,aps,longbibliography]{revtex4-2}

\usepackage{graphicx}
\usepackage{dcolumn}
\usepackage{bm}
\usepackage{color} 
\usepackage{amsmath}
\usepackage{mathrsfs}
\usepackage{hyperref} 
\hypersetup{
	colorlinks=true,
	linkcolor=blue,
	filecolor=blue,      
	citecolor=blue,
	urlcolor=blue  
}

\begin{document}

\title{Three-Dimensional Multimode Open-System Theory and Experiments on Orbital-Angular-Momentum Biphotons}

\author{Chang-Wei Lin,$^1$ Yi-Ting Ma,$^1$ and Yong-Fan Chen$^{1,2}$}

\email{yfchen@mail.ncku.edu.tw}

\affiliation{
$^1$Department of Physics, National Cheng Kung University, Tainan 70101, Taiwan\\ 
$^2$Center for Quantum Frontiers of Research $\&$ Technology, Tainan 70101, Taiwan
}

\date{December 1, 2026}



\begin{abstract}

We develop a three-dimensional (3D) multimode open-system quantum framework for structured biphoton generation via spontaneous four-wave mixing in cold atomic ensembles. By combining the Heisenberg--Langevin and 3D Maxwell--Schr\"odinger equations with a Laguerre--Gaussian mode expansion, the theory incorporates both transverse multimode propagation and atomic quantum noise, predicting absolute mode-resolved generation rates, pairing ratios, and temporal cross-correlations. We identify distinct roles of the two pump fields in spatial-mode engineering, showing that the transverse driving-field profile primarily determines the orbital angular momentum (OAM) spectrum, whereas the spatial extent of the coupling field governs photon-pair preservation in higher-order modes through electromagnetically induced transparency. Coherent radial-mode contributions under spiral-phase projection reshape the detected OAM spectrum and temporal correlations, while Gouy-phase effects contribute to pairing differences between forward and backward geometries. The calculations reproduce the dominant coincidence levels, temporal envelopes, and OAM-channel selection measured in a cold $^{87}$Rb ensemble across three distinct configurations without mode-dependent fitting parameters. The framework provides a predictive basis for engineering narrowband multimode quantum light sources and spatially structured atom--photon interfaces.

\end{abstract}

\maketitle


\newcommand{\FigOne}{
    \begin{figure}[t]
    \centering
    \includegraphics[width = 8.6 cm]{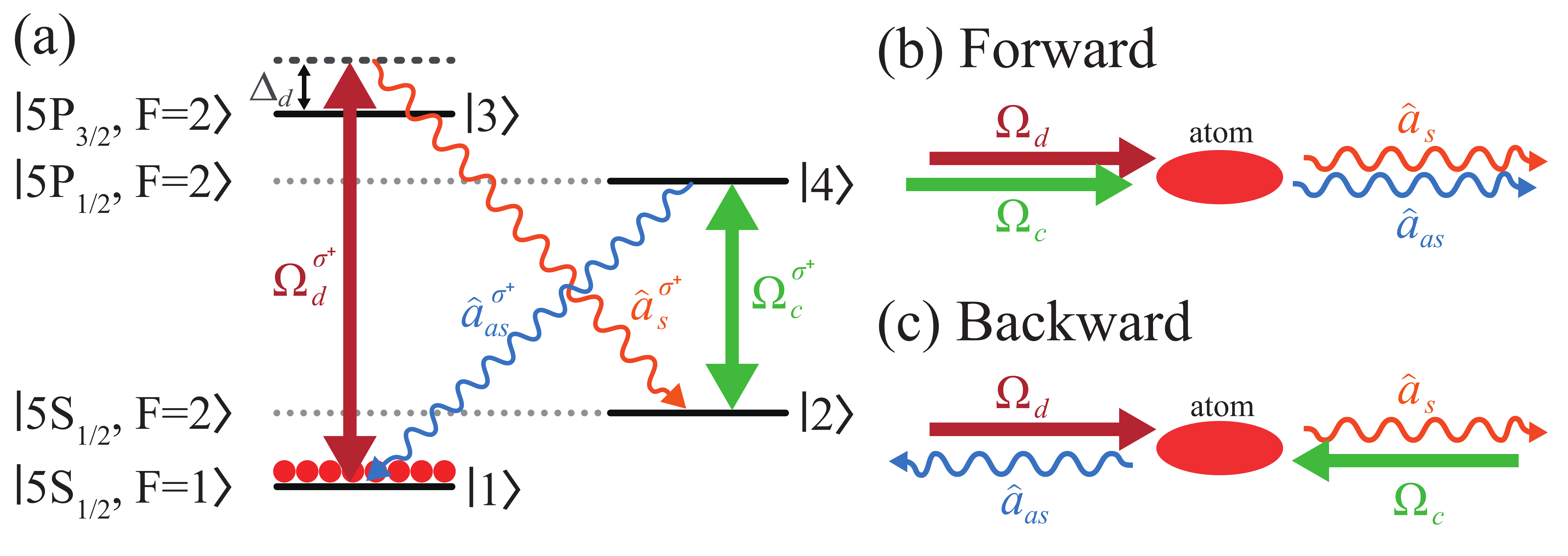}
    \caption{
    (a) Energy-level diagram of the $^{87}$Rb double-$\Lambda$ system used for SFWM. (b) Forward-propagation geometry. (c) Backward-propagation geometry.
    }
    \label{fig:1}
    \end{figure}
}
\newcommand{\FigTwo}{
    \begin{figure*}[t]
    \centering
    \includegraphics[width = 17.6 cm]{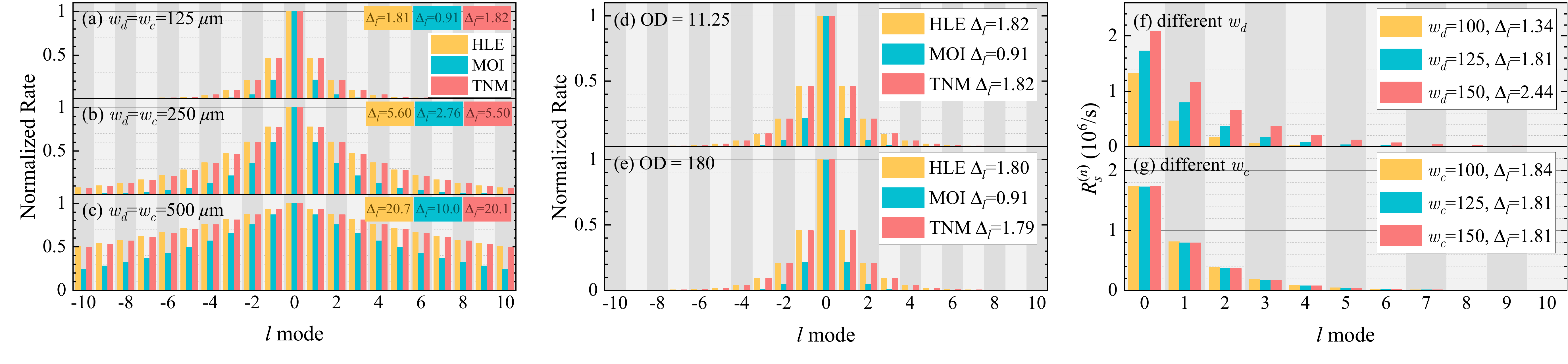}
    \caption{
    (a)--(c) Comparison of the normalized Stokes photon generation rates predicted by the 3D-HLE, MOI, and TNM models for pump waists $w_d=w_c=125~\mu\mathrm{m}$, $250~\mu\mathrm{m}$, and $500~\mu\mathrm{m}$, respectively. Each spectrum is normalized to its $l=0$ value. The colored boxes indicate the corresponding $\Delta_l$ values for each model, with colors matching those of the bars. (d)--(e) Normalized Stokes photon generation rates predicted by the 3D-HLE, MOI, and TNM models for $\mathrm{OD}=11.25$ and $180$, respectively. The MOI spectrum is identical in both panels because the model has no OD parameter. The corresponding $\Delta_{l}$ values are indicated in the legend. (f)--(g) Absolute mode-resolved Stokes photon generation rates for varying driving- and coupling-field waists. (f) Driving waists $w_d=100$, $125$, and $150~\mu\mathrm{m}$ at fixed $w_c=125~\mu\mathrm{m}$. (g) Coupling waists $w_c=100$, $125$, and $150~\mu\mathrm{m}$ at fixed $w_d=125~\mu\mathrm{m}$. The corresponding OAM bandwidths, $\Delta_{l}$, are indicated in the legend. All plotted generation rates correspond to the $p=0$ output modes. The OAM bandwidths are evaluated using the full mode distributions, including modes beyond the plotted range. All other system parameters are the same as the reference conditions.
    }
    \label{fig:2}
    \end{figure*}
}
\newcommand{\FigThree}{
    \begin{figure*}[t]
    \centering
    \includegraphics[width = 17.6 cm]{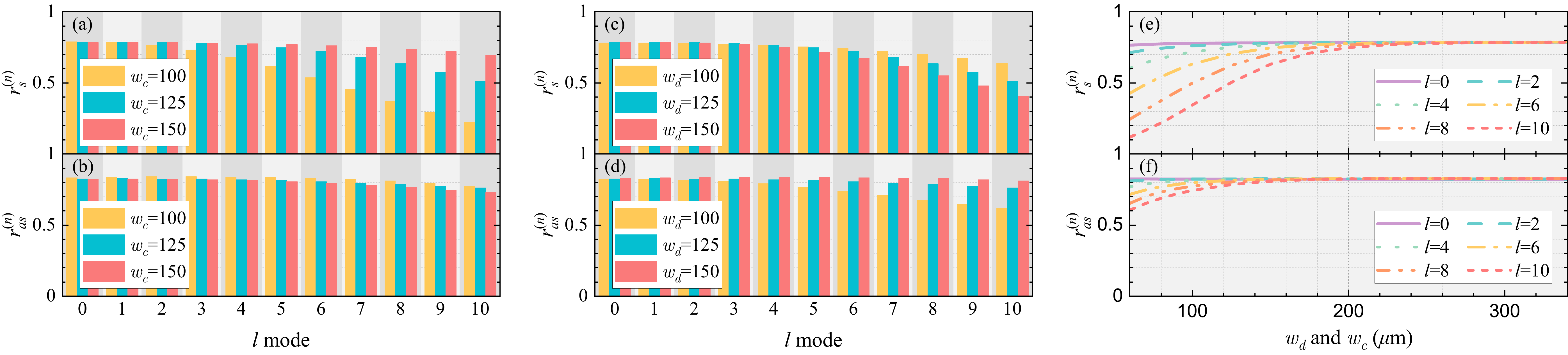}
    \caption{
    Dependence of the mode-resolved pairing ratios on the driving and coupling waists. (a)--(b) Stokes and anti-Stokes pairing ratios, $r_{s}^{(n)}$ and $r_{as}^{(n)}$, respectively, for coupling waists $w_c=100$, $125$, and $150~\mu\mathrm{m}$, with $w_d=125~\mu\mathrm{m}$. (c)--(d) Corresponding pairing ratios for driving waists $w_d=100$, $125$, and $150~\mu\mathrm{m}$, with $w_c=125~\mu\mathrm{m}$. (e)--(f) The Stokes and anti-Stokes pairing ratios, respectively, plotted as functions of the varied $w_d=w_c$ for selected OAM mode indices $l$. All results are restricted to radial modes with $p=0$. All other system parameters are the same as the reference conditions.
    }
    \label{fig:3}
    \end{figure*}
}
\newcommand{\FigFour}{
    \begin{figure*}[t]
    \centering
    \includegraphics[width = 17.8 cm]{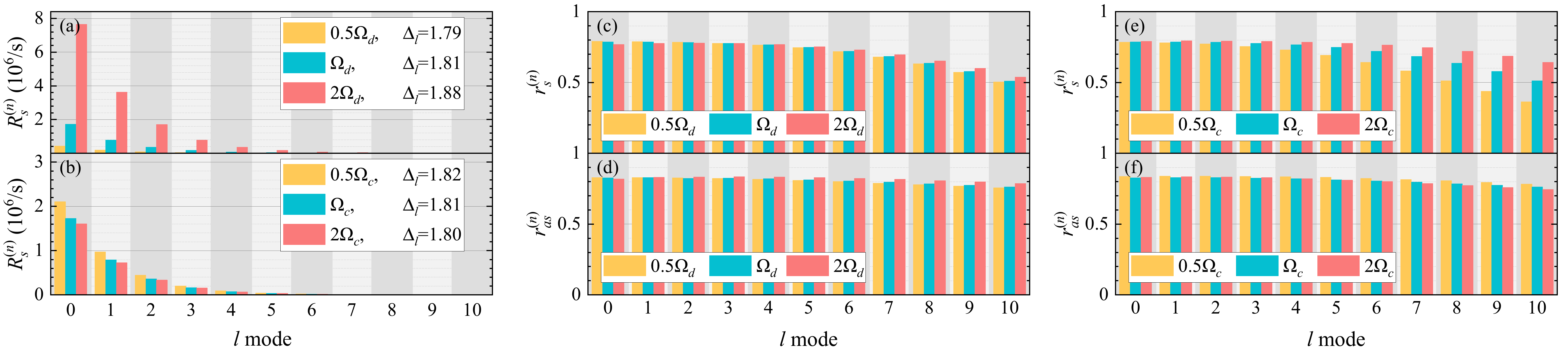}
    \caption{
    Dependence of the Stokes photon generation rate and mode-resolved pairing ratios on the peak Rabi frequencies of the driving and coupling fields. (a)--(b) Stokes photon generation rates for peak Rabi frequencies of $0.5\Omega_d$, $\Omega_d$, and $2\Omega_d$, and $0.5\Omega_c$, $\Omega_c$, and $2\Omega_c$, respectively, with the other Rabi frequency held at its reference value. Here, $\Omega_d$ and $\Omega_c$ denote the reference peak Rabi frequencies. The OAM bandwidths, $\Delta_{l}$, are indicated in the legends. (c)--(d) Stokes and anti-Stokes pairing ratios, $r_{s}^{(n)}$ and $r_{as}^{(n)}$, respectively, for different driving-field Rabi frequencies. (e)--(f) Corresponding pairing ratios for different coupling-field Rabi frequencies. All results correspond to the $p=0$ radial modes. All other system parameters are the same as the reference conditions.
    }
    \label{fig:4}
    \end{figure*}
}
\newcommand{\FigFive}{
    \begin{figure*}[t]
    \centering
    \includegraphics[width = 17.6 cm]{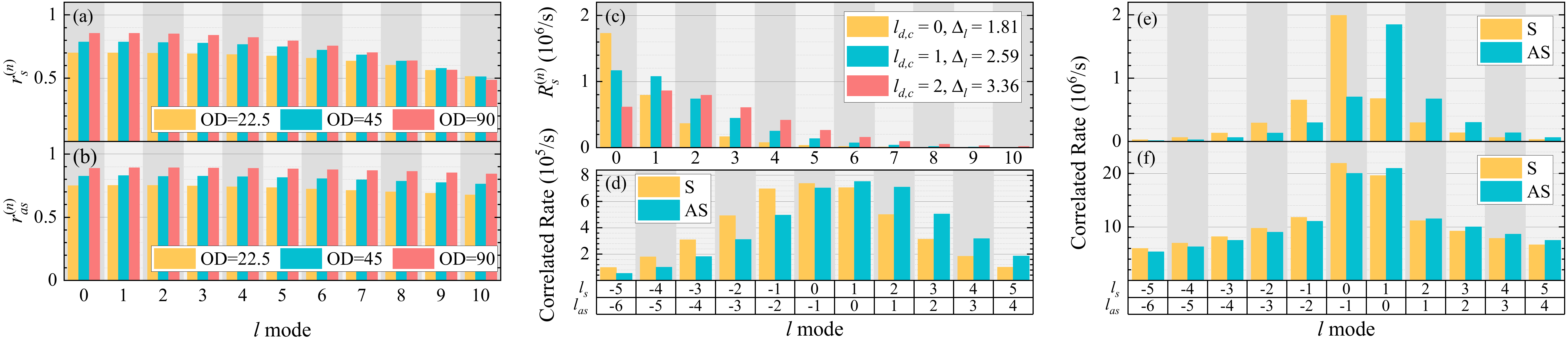}
    \caption{
    Dependence of the mode-resolved pairing ratios, OAM distributions, and correlated photon generation rates on OD and pump OAM modes. (a)--(b) Stokes and anti-Stokes pairing ratios, $r_{s}^{(n)}$ and $r_{as}^{(n)}$, respectively, for $\mathrm{OD}=22.5$, $45$, and $90$. (c) Stokes photon generation rates for $l_d=l_c=0$, $1$, and $2$, with both pump fields in LG modes with $p=0$ and their respective powers held fixed. Here, $l_d$ and $l_c$ are defined relative to the respective pump propagation directions. The OAM bandwidths, $\Delta_{l}$, are indicated in the legends. (d) Correlated Stokes and anti-Stokes photon generation rates when the driving field carries $\mathrm{LG}_{l=1}^{p=0}$ and the coupling field is Gaussian, with the corresponding Stokes and anti-Stokes OAM indices indicated below the horizontal axis. (e) Corresponding correlated photon generation rates when the coupling field carries $\mathrm{LG}_{l=-1}^{p=0}$ and the driving field is Gaussian. (f) Correlated photon generation rates for the configuration in (e), obtained by summing over radial modes from $p=0$ to $60$. Panels (a)--(e) include only the $p=0$ output modes. All other system parameters are the same as the reference conditions.
    }
    \label{fig:5}
    \end{figure*}
}
\newcommand{\FigSix}{
    \begin{figure*}[t]
    \centering
    \includegraphics[width = 17.8 cm]{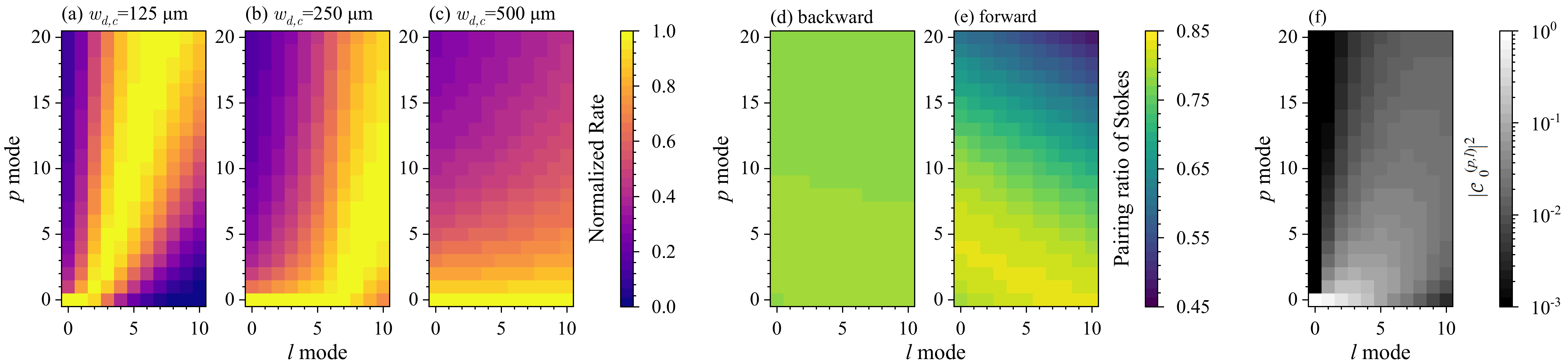}
    \caption{
    Dependence of the radial-mode-resolved Stokes-mode distributions and pairing ratios on the pump waists and propagation geometry, together with spiral-phase projection probabilities. (a)--(c) Normalized correlated Stokes photon generation rates in the LG basis for $w_d=w_c=125$, $250$, and $500~\mu\mathrm{m}$, respectively, where the rates for each $l$ mode are normalized to the corresponding maximum over $p$. (d)--(e) Stokes pairing ratio $r_{s}^{(n)}$ in the LG basis for backward and forward SFWM at $w_d=w_c=500~\mu\mathrm{m}$, respectively. (f) Projection probability $|\mathcal{C}_0^{(p,l)}|^2$ for an input $\mathrm{LG}_l^p$ mode to couple into the fundamental Gaussian mode after removal of its azimuthal phase by a conjugate spiral phase. All other system parameters in panels (a)--(e) are the same as the reference conditions.
    }
    \label{fig:6}
    \end{figure*}
}
\newcommand{\FigSeven}{
    \begin{figure*}[t]
    \centering
    \includegraphics[width = 17.8 cm]{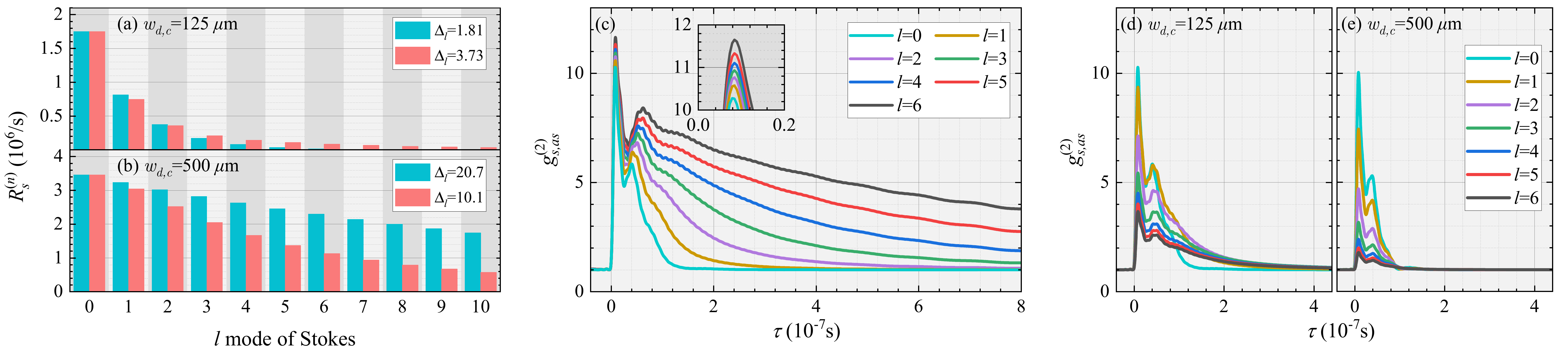}
    \caption{
    Comparison of OAM-mode distributions and biphoton cross-correlations for LG modes with $p=0$ and after spiral-phase projection. (a)--(b) Stokes photon generation rates for $w_d=w_c=125~\mu\mathrm{m}$ and $500~\mu\mathrm{m}$, respectively. The cyan bars represent generation rates of LG modes with $p=0$, whereas the red bars represent Gaussian-mode detection rates including radial-mode contributions after spiral-phase projection. The OAM bandwidths, $\Delta_{l}$, are indicated in the legends. (c) Biphoton cross-correlation functions $g_{s,as}^{(2)}(\tau)$ for OAM modes with $p=0$. The inset enlarges the peak region for comparison of the peak amplitudes. (d)--(e) Corresponding $g_{s,as}^{(2)}(\tau)$ functions after spiral-phase projection for $w_d=w_c=125~\mu\mathrm{m}$ and $500~\mu\mathrm{m}$, respectively. All other system parameters are the same as the reference conditions.
    }
    \label{fig:7}
    \end{figure*}
}
\newcommand{\FigEight}{
    \begin{figure*}[t]
    \centering
    \includegraphics[width = 17.8 cm]{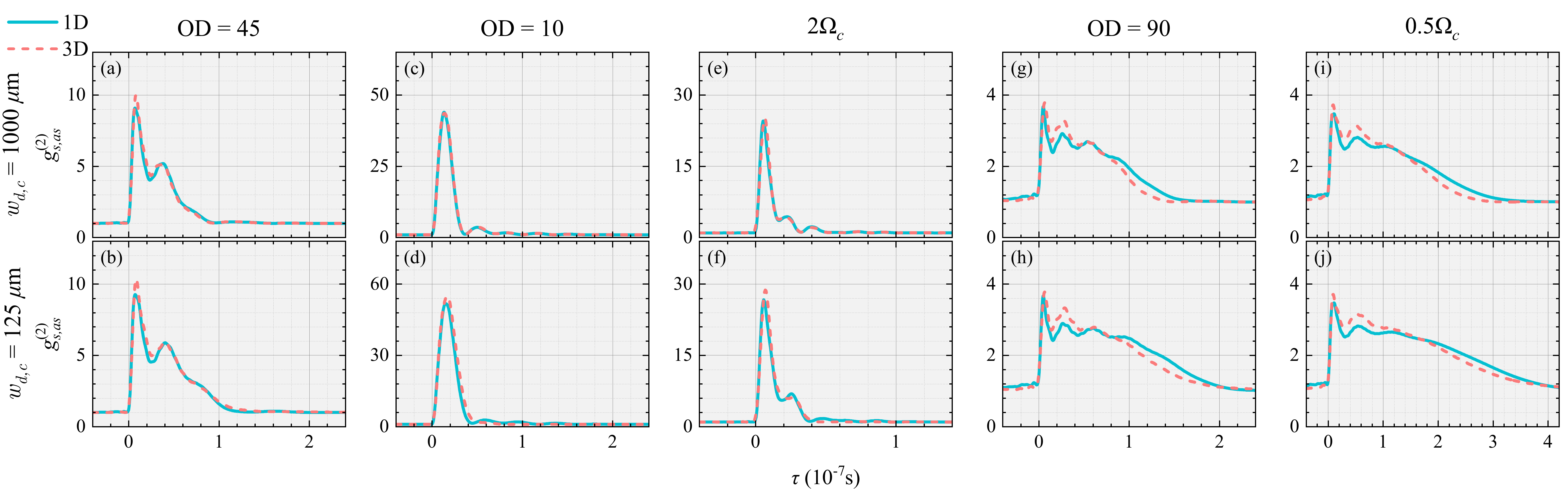}
    \caption{
    Comparison of biphoton cross-correlation functions $g_{s,as}^{(2)}(\tau)$ predicted by the 1D model and the LG mode with $l=p=0$ in the 3D model under different system parameters. The upper and lower panels correspond to $w_d=w_c=1000~\mu\mathrm{m}$ and $125~\mu\mathrm{m}$, respectively. (a)--(b) $\mathrm{OD}=45$; (c)--(d) $\mathrm{OD}=10$; (e)--(f) $2\Omega_c$; (g)--(h) $\mathrm{OD}=90$; and (i)--(j) $0.5\Omega_c$, with $\Omega_c$ defined under the reference conditions. The solid cyan curves represent the 1D model, whereas the dashed red curves represent the LG mode with $l=p=0$ of the 3D model. All other system parameters are the same as the reference conditions.
    }
    \label{fig:8}
    \end{figure*}
}
\newcommand{\FigNine}{
    \begin{figure}[t]
    \centering
    \includegraphics[width = 8.7 cm]{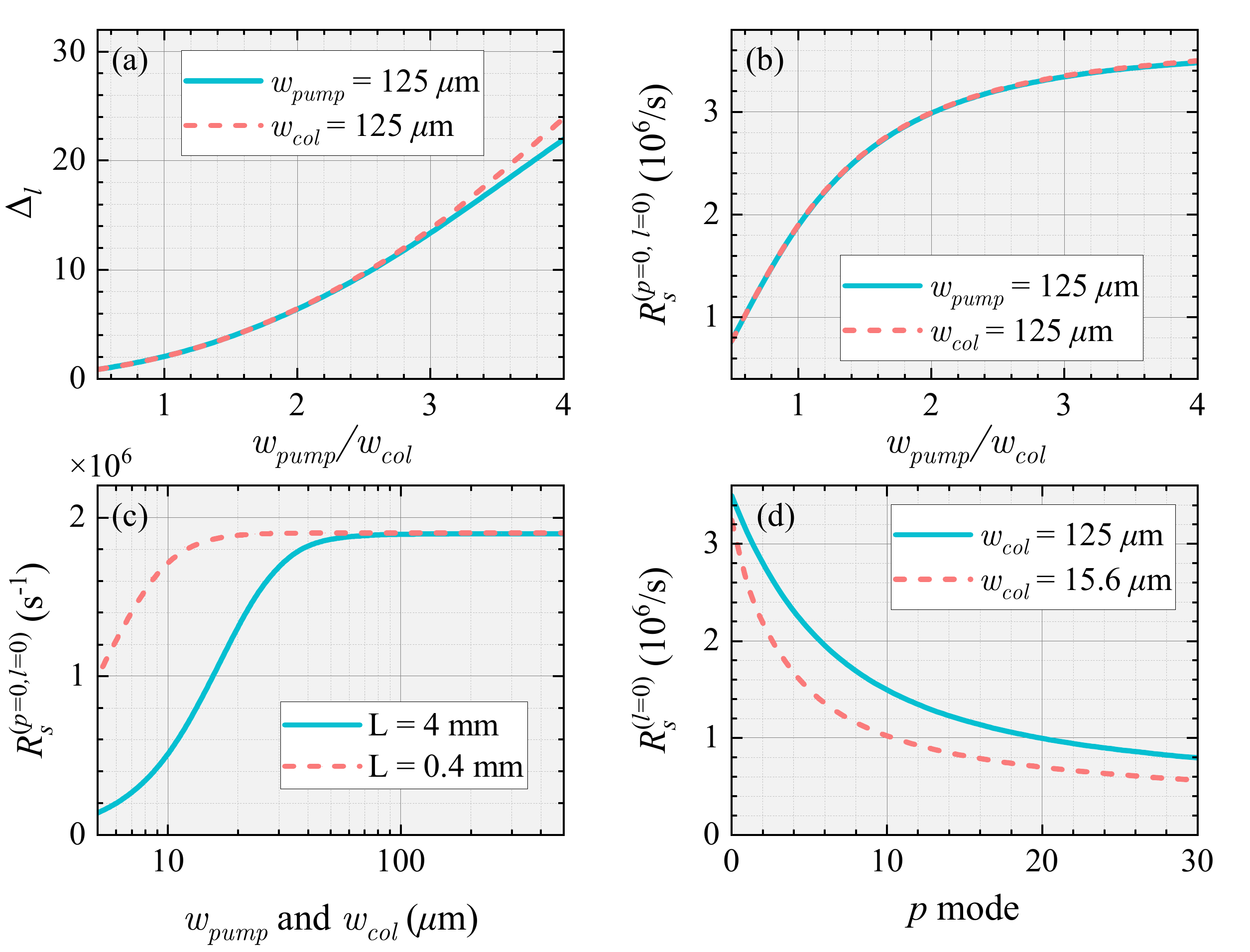}
    \caption{
    Dependence of the OAM bandwidth and Stokes photon generation rate on the pump and collection waists. (a) OAM bandwidth $\Delta_{l}$ as a function of the waist ratio $w_{pump}/w_{col}$. The solid cyan curve is obtained by varying $w_{col}$ with $w_{pump}=125~\mu\mathrm{m}$ fixed, whereas the dashed red curve is obtained by varying $w_{pump}$ with $w_{col}=125~\mu\mathrm{m}$ fixed. (b) Corresponding generation rate of the Stokes LG mode with $l=p=0$ under the same two waist variations. (c) Generation rate of the Stokes LG mode with $l=p=0$ as $w_{pump}=w_{col}$ varies, shown for medium lengths $L=4~\mathrm{mm}$ and $0.4~\mathrm{mm}$ at fixed OD. (d) Radial-mode-resolved Stokes photon generation rates for $l=0$ at a fixed waist ratio $w_{pump}/w_{col}=4$, comparing $w_{col}=125~\mu\mathrm{m}$ and $15.6~\mu\mathrm{m}$. All other system parameters are the same as the reference conditions.
    }
    \label{fig:9}
    \end{figure}
}
\newcommand{\FigTen}{
    \begin{figure}[t]
    \centering
    \includegraphics[width = 8.2 cm]{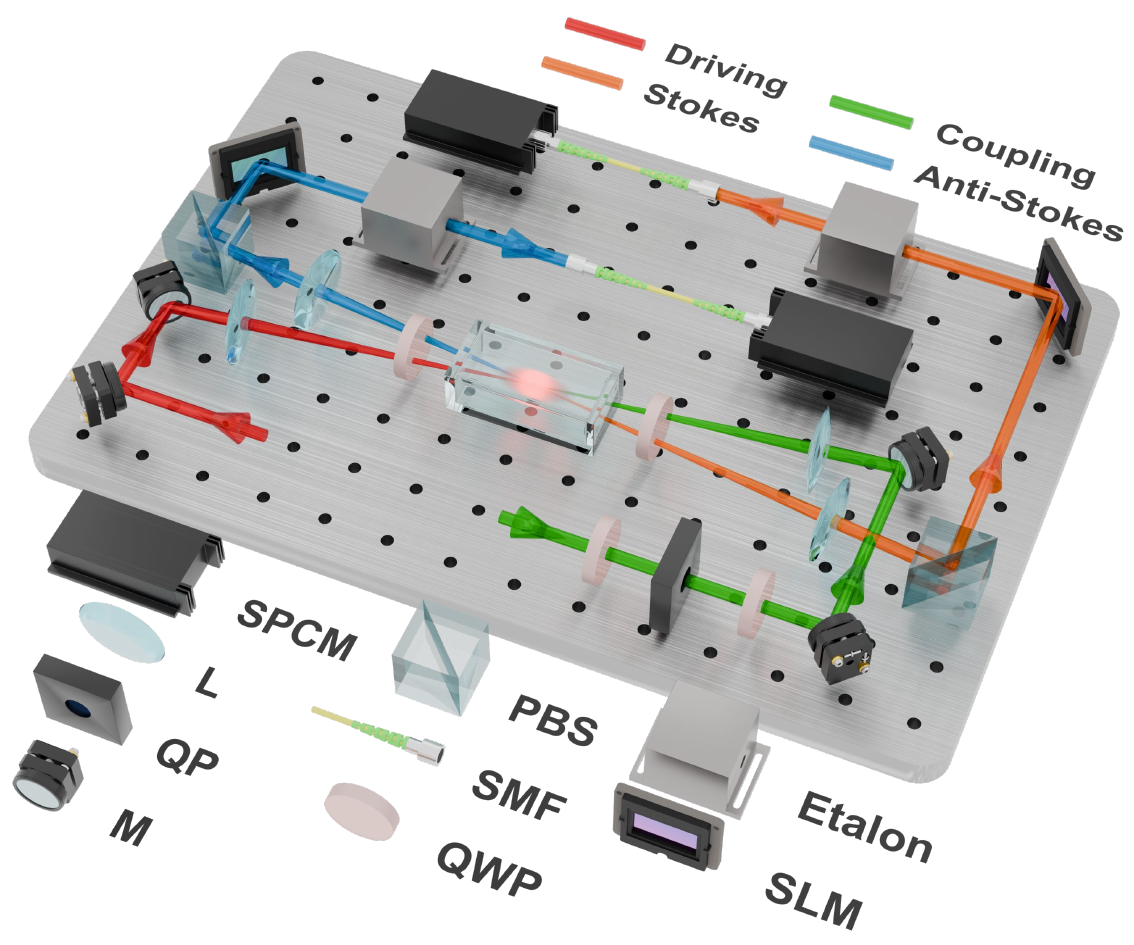}
    \caption{
    Experimental configuration of the SFWM biphoton source and OAM projection setup. M: mirror; QWP: quarter-wave plate; L: lens; SMF: single-mode fiber; PBS: polarizing beam splitter; SPCM: single-photon counting module; SLM: spatial light modulator; QP: electrically controlled q-plate.
    }
    \label{fig:10}
    \end{figure}
}
\newcommand{\FigEleven}{
    \begin{figure*}[t]
    \centering
    \includegraphics[width = 17.8 cm]{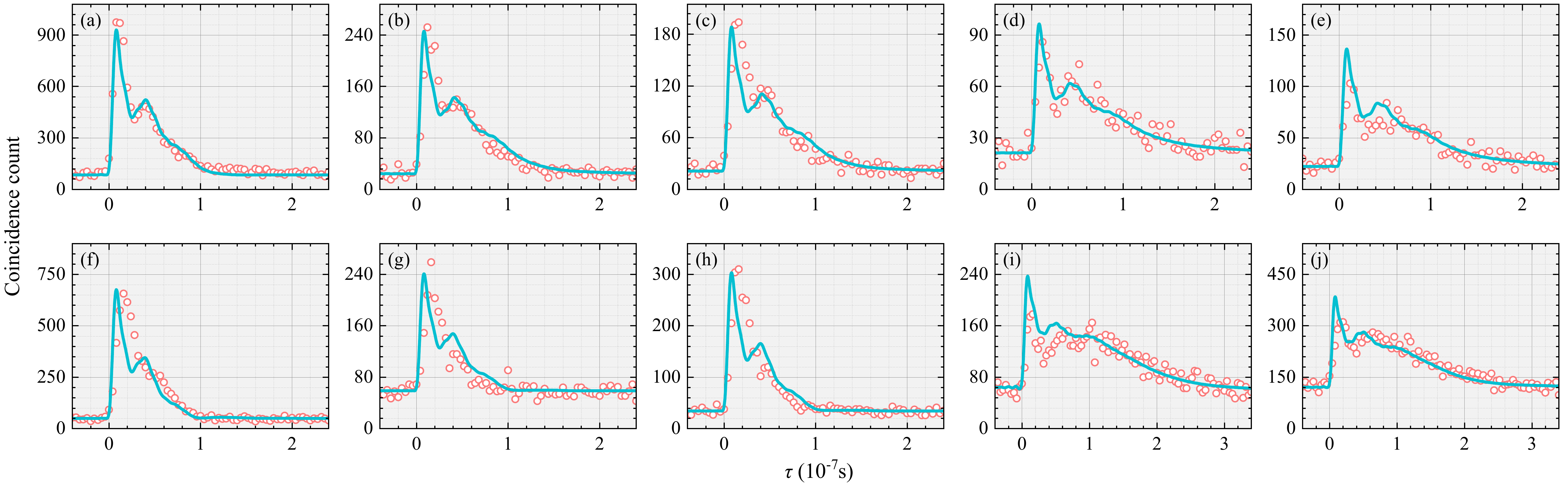}
    \caption{
    Comparison of measured and calculated time-resolved coincidence counts. The solid curves represent the theoretical predictions, while the open circles denote the experimental data. (a)--(e) Measurements under the reference experimental conditions with coupling waist $w_c=155~\mu\mathrm{m}$ for Stokes OAM modes $l_s=0,1,-1,2,$ and $-2$, respectively, with the anti-Stokes mode selected according to the expected OAM correlations in backward SFWM. (f)--(h) Measurements with the coupling waist increased to $w_c=310~\mu\mathrm{m}$ while maintaining the same peak coupling Rabi frequency, for $l_s=0,1,$ and $-1$, respectively. (i)--(j) Measurements with a coupling field carrying $l_c=-1$, showing the allowed OAM-correlated channels $(l_s,l_{as})=(1,0)$ and $(0,-1)$, respectively. The acquisition times are $7.5$~min for (a) and (f), $22.5$~min for (b), (c), (i), and (j), $150$~min for (d) and (e), and $30$~min for (g) and (h). The experimental time-bin width is $4~\mathrm{ns}$.
    }
    \label{fig:11}
    \end{figure*}
}
\newcommand{\FigCOne}{
    \begin{figure}[t]
    \centering
    \includegraphics[width = 5.8 cm]{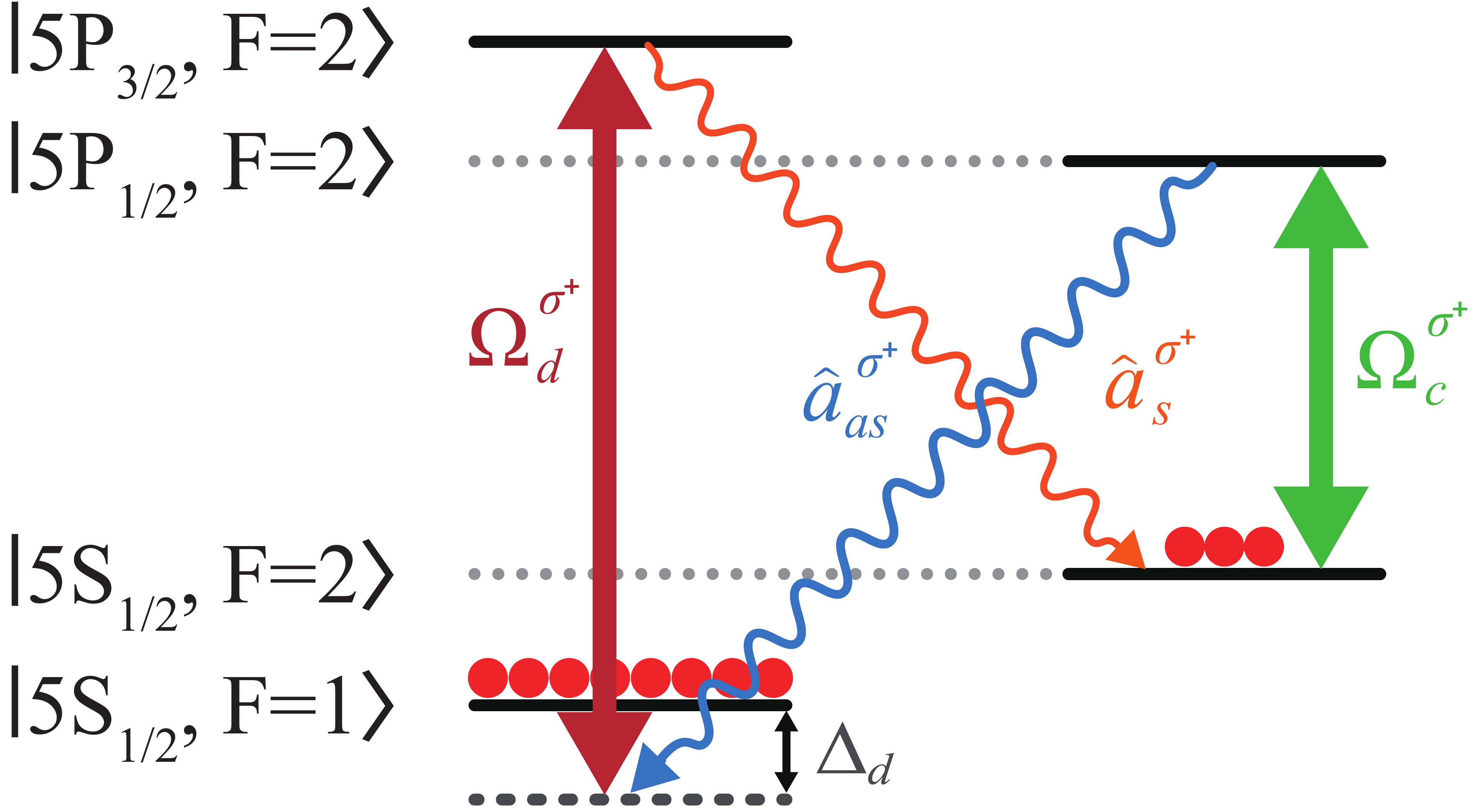}
    \caption{
    Energy-level diagram of the additional Raman pathway associated with the generation of uncorrelated Stokes and anti-Stokes noise.
    }
    \label{fig:c1}
    \end{figure}
}


\section{Introduction} 

The spatial degrees of freedom of light have emerged as an important resource for both classical and quantum photonics. Among them, orbital angular momentum (OAM) provides a particularly convenient discrete basis for encoding and manipulating structured optical fields. Laguerre--Gaussian (LG) modes with an azimuthal index \(l\) carry an OAM of \(l\hbar\) per photon and form a discrete, in principle unbounded, set of mutually orthogonal spatial states \cite{LGmode1,LGmode2,LGmode3}. This enlarged state space offers capabilities beyond those available from conventional two-dimensional photonic encodings. OAM has consequently been exploited for high-dimensional entanglement \cite{Entangle1,Entangle2,Entangle3,Entangle4,entangle5}, quantum key distribution \cite{QKD1,QKD2,QKD3,QKD4}, high-capacity communication \cite{Com1,Com2,Com4}, quantum memories \cite{Mem1,Mem2,Mem3,Mem4}, multipartite entanglement \cite{Sps1,Sps2}, and entanglement swapping \cite{Sps3}. Although practical implementations are necessarily restricted to a finite number of modes, increasing the accessible Hilbert-space dimension allows more information to be encoded per photon and provides additional resources for high-dimensional quantum communication and quantum-information processing.

OAM is attractive for entangled-photon generation because angular-momentum conservation naturally imposes correlations between the spatial modes participating in nonlinear optical processes. This principle was established in spontaneous parametric down-conversion (SPDC) \cite{Entangle1,OAMT1,OAMT3} and has subsequently been extended to atomic systems. OAM entanglement between a collective atomic excitation and a photon was demonstrated in Raman schemes based on the Duan--Lukin--Cirac--Zoller protocol \cite{OAMd1,OAMd2}, while OAM-entangled photon pairs were generated through atomic spontaneous four-wave mixing (SFWM) in hot \cite{OAMh1,OAMh2} and cold \cite{OAMc1,OAMc2,My1} ensembles. Atomic SFWM can provide narrowband photons with long temporal coherence, while electromagnetically induced transparency (EIT) enables control of their temporal waveforms \cite{SFWM1,SFWM2,EIT}. In addition, high-dimensional OAM entanglement and path--OAM hyperentanglement have been realized in warm atomic ensembles \cite{OAM6,OAM7}. These developments demonstrate that atomic OAM biphotons combine high-dimensional spatial encoding with narrowband temporal properties relevant to atom--photon quantum interfaces.

A quantitative description of structured biphoton generation requires the simultaneous treatment of transverse mode structure, nonlinear light--matter interaction, and propagation through the generating medium. Previous spatial-mode studies of atomic four-wave mixing (FWM) have often used LG-mode overlap and phase-matching analyses \cite{OAM3,OAM4,OAM5}. Such approaches successfully capture OAM selection rules, spiral bandwidth, and Gouy-phase-dependent angular--radial mode conversion. However, these treatments do not describe the resonant atomic medium as a microscopic open system during propagation, so absorption, dispersion, and spatially varying light--matter coupling are not generally treated self-consistently with the generated quantum fields. These approaches therefore provide useful spatial-mode insight but are not expected to give a complete quantitative description when the medium substantially modifies the generated fields.

More complete quantum descriptions of the transverse biphoton state have been developed for SPDC. Torres \textit{et al.} \cite{OAMT1} formulated the spatial two-photon amplitude in transverse-momentum space, establishing the dependence of the OAM spiral bandwidth on the pump waist and crystal length. Law and Eberly \cite{OAMT2} subsequently used a Schmidt decomposition to show that spatial entanglement is distributed over the orbital-angular-momentum and radial transverse-wave-vector degrees of freedom and is governed by transverse-momentum conservation and longitudinal phase matching. Miatto \textit{et al.} \cite{OAMT3} further developed an explicit LG decomposition retaining both the azimuthal and radial indices $(l,p)$ together with finite-crystal phase matching. These theories provide a detailed description of the coherent transverse structure of the biphoton state, including its OAM and radial correlations as well as measures of spatial entanglement. However, the nonlinear medium is represented through the interaction and phase-matching response, while the subsequent mode-dependent propagation of the quantum fields is not treated as a dynamical open-system problem.

More recently, da Motta and Vianna \cite{OAMT4} developed a paraxial treatment of FWM with structured light based on an effective third-order nonlinear interaction Hamiltonian. Their framework expands the generated quantum fields in a discrete paraxial-mode basis and describes the multimode biphoton state with finite-medium phase matching and structured pump fields. It therefore provides a close spatial-mode reference for the present work. A key distinction lies in the treatment of the nonlinear medium. The light--matter interaction in that approach is represented by a prescribed macroscopic third-order susceptibility $\chi^{(3)}$, whereas in the present work the spatially and frequency-dependent atomic response is derived microscopically from the Heisenberg--Langevin equations (HLEs) and coupled to three-dimensional (3D) propagation. Absorption, dispersion, EIT-assisted propagation, and spatial-mode coupling then emerge dynamically, while Langevin noise associated with atomic relaxation is retained explicitly, enabling absolute mode-resolved generation rates, pairing ratios, and temporal cross-correlations to be predicted within the same open-system framework.

For resonant atomic SFWM, the atomic ensemble constitutes an open quantum system in which vacuum fluctuations associated with dissipative reservoirs generate Langevin-noise contributions alongside coherently paired Stokes and anti-Stokes photons. These contributions are essential for predicting absolute photon-generation rates, pairing ratios, and signal-to-background levels. Previous HLE-based studies have distinguished paired and unpaired photon contributions and related their relative weights to optical depth (OD), ground-state decoherence, and phase mismatch \cite{Lab1,Lab3}. However, the pairing-ratio treatment is based on one-dimensional (1D) propagation and does not resolve the LG-mode structure. Microscopic multimode HLE descriptions have been developed for multi-pump FWM in hot vapors using a Floquet expansion \cite{OtherT1}. That approach describes pump-induced discrete propagation modes and their gain and quantum correlations, whereas the present study resolves the radial and azimuthal LG modes of cold-atom SFWM together with their 3D propagation and measured biphoton correlations.

In this work, we develop an LG-mode-resolved open-system framework by combining the HLEs with 3D Maxwell--Schr\"odinger equations (MSEs) and an LG-mode expansion of the quantum fields. The HLE treatment incorporates the coherent atom--field interaction together with the vacuum fluctuations associated with atomic relaxation, while the 3D propagation model retains diffraction and the spatially varying interaction across the atomic ensemble. Expanding the Stokes and anti-Stokes field operators in the LG basis converts the continuous transverse dynamics into a multimode description indexed by the azimuthal and radial quantum numbers \(l\) and \(p\). The resulting framework simultaneously provides the spatial-mode spectrum, absolute mode-resolved photon-generation rates, paired and unpaired contributions, pairing ratios, and temporal cross-correlation functions \(g_{s,as}^{(2)}(\tau)\).

We use this framework to investigate several aspects of atomic multimode SFWM that are not fully captured by reduced spatial-overlap models. We benchmark the calculated OAM spectrum against mode-overlap and perturbative nonlinear models, identify the distinct spatial controls of biphoton generation and correlation preservation, and examine the redistribution of OAM produced by structured pump fields. The radial-mode degree of freedom is treated explicitly, revealing its dependence on the pump and collection waists and its role in realistic spiral-phase OAM projection \cite{SPP}. We further show that forward and backward SFWM geometries exhibit qualitatively different high-order-mode behavior owing to mode-dependent Gouy-phase matching. Finally, comparison with the conventional 1D approximation identifies the regimes in which transverse propagation can be represented by an effective coupling strength and those in which the full spatial dynamics must be retained.

The theory is experimentally tested using backward SFWM in a cold \(^{87}\mathrm{Rb}\) double-\(\Lambda\) ensemble. Three sets of mode-resolved Stokes--anti-Stokes cross-correlation measurements are performed by varying the detected OAM projection, the coupling-beam waist, and the OAM carried by the coupling field. After incorporating the relevant spatial projection and background contributions, the calculated temporal correlations reproduce the measured mode dependence across these configurations. Together, these measurements provide complementary tests of the multimode theory and establish a quantitative connection between the 3D open-system dynamics and the measured OAM-resolved correlations.


\section{Theoretical Framework} 

Our approach combines the HLEs with a 3D Maxwell--Schr\"odinger propagation model to describe the generation and evolution of biphotons in an atomic ensemble. The HLEs describe coherent light--matter interactions, atomic relaxation, and the associated Langevin noise. The resulting atomic polarization serves as the source term for the MSEs, which retain transverse diffraction within the paraxial approximation. Unlike conventional 1D treatments, the present approach explicitly retains the transverse spatial degrees of freedom, enabling a multimode description of the generated quantum fields.

To illustrate the proposed framework, we consider SFWM in a cold $^{87}\mathrm{Rb}$ atomic ensemble with a double-$\Lambda$ level configuration, as shown in Fig.~\ref{fig:1}(a). The interaction Hamiltonian under the rotating-wave approximation is given by
\begin{align}
	\hat{H}=&-\frac{\hbar N}{2V}\int_{V}d^3{r} (\Omega_d \hat{\sigma}_{31} + \Omega_c \hat{\sigma}_{42} + 2g_s \hat{a}_s\hat{\sigma}_{32} \\ \notag
	&+ 2g_{as}\hat{a}_{as}\hat{\sigma}_{41}e^{-i\Delta kz} + \Delta_d\hat{\sigma}_{33} + \Delta_c\hat{\sigma}_{44} + \mathrm{h.c.}),
\end{align}
where $N$ is the total number of atoms in the ensemble and $V$ is the volume of the atomic medium. $\hat{\sigma}_{ij}$ denotes the local collective atomic operator corresponding to $|i\rangle\langle j|$. The driving and coupling fields are characterized by $(\Omega_d,\Delta_d)$ and $(\Omega_c,\Delta_c)$, respectively, where $\Omega$ denotes the Rabi frequency and $\Delta$ the detuning. The longitudinal phase mismatch is defined as $\Delta k=k_{d,z}+k_{c,z}-k_{s,z}-k_{as,z}$, where the wave-vector components carry signs according to their propagation directions. The operators $\hat a_s$ and $\hat a_{as}$ denote the slowly varying paraxial field envelopes of the Stokes and anti-Stokes fields, respectively.

We adopt the normalization $\hat{\mathbf E}^{(+)}_\mu(\mathbf r,t)=\mathbf e_\mu\sqrt{\hbar\omega_\mu/(2\epsilon_0L)}\,\hat a_\mu(\mathbf r,t)e^{i(\mathbf k_\mu\cdot\mathbf r-\omega_\mu t)}$, where $\mu\in\{s,as\}$. Accordingly, $\hat a_\mu$ has dimensions of inverse length, while its LG-mode expansion coefficients introduced below are dimensionless. $g_s$ and $g_{as}$ represent the coupling strengths of Stokes and anti-Stokes fields, respectively, defined by $g_\mu = (\mathbf{d}_\mu \cdot \mathbf{e}_\mu / \hbar)\sqrt{\hbar\omega_\mu/(2\epsilon_0 L)}$. Here $\mathbf d_\mu$, $\mathbf e_\mu$, and $L$ denote the transition dipole matrix element, polarization unit vector, and atomic-medium length, respectively. The quantum-field operators, atomic operators, and classical Rabi frequencies retain their dependence on $\mathbf r=(x,y,z)$, allowing spatially varying light--matter interactions and transverse-mode coupling.

The HLEs govern the evolution of collective atomic operators, accounting for coherent light--matter interactions, atomic relaxation, and reservoir-induced quantum fluctuations \cite{HLE1,HLE2},
\begin{align}
	\frac{\partial \hat{\sigma}_{ij}}{\partial t} = -\frac{i}{\hbar} [\hat{\sigma}_{ij}, \hat{H}] + \hat{\mathcal{R}}_{ij} + \hat{F}_{ij},
\end{align}
where $\hat{\mathcal{R}}_{ij}$ denotes the relaxation terms and $\hat{F}_{ij}$ represents the Langevin noise operators associated with the coupling between the atomic system and the vacuum reservoir.

To describe the propagation and transverse diffraction of the generated Stokes and anti-Stokes fields through the cold atomic ensemble, we employ the 3D MSEs under the paraxial approximation \cite{theory1},
\begin{align}
	\left(\frac{1}{c}\frac{\partial}{\partial t} + \frac{\partial}{\partial z} - \frac{i}{2k_s}\nabla^2_{\bot}\right)\hat{a}_s &= i\frac{NLg_s^*}{Vc}\hat{\sigma}_{23}^{(1)}, \label{MSE1 s}\\
	\left(\frac{1}{c}\frac{\partial}{\partial t} \pm \frac{\partial}{\partial z} + \frac{i}{2k_{as}}\nabla^2_{\bot}\right)\hat{a}_{as}^\dagger &= -i\frac{NLg_{as}}{Vc}\hat{\sigma}_{41}^{(1)}e^{-i\Delta kz}. \label{MSE1 as}
\end{align}
Here, $\nabla^2_{\bot} = \partial^2/\partial x^2 + \partial^2/\partial y^2$ denotes the transverse Laplacian responsible for spatial diffraction. The collective atomic operators $\hat{\sigma}_{23}^{(1)}$ and $\hat{\sigma}_{41}^{(1)}$ are obtained from a first-order perturbative solution of the HLEs \cite{Lab1}. The plus and minus signs in Eq.~(\ref{MSE1 as}) correspond to the forward and backward SFWM configurations illustrated in Figs.~\ref{fig:1}(b) and \ref{fig:1}(c), respectively.

\FigOne

 We first express the operators in the frequency domain using the Fourier transform
\begin{align}
	\left\{
	\begin{aligned}
		&\hat{O}(\mathbf{r},t) = \int d\omega \tilde{O}(\mathbf{r},\omega)e^{-i\omega t}, \\
		&\hat{O}^\dagger(\mathbf{r},t) = \int d\omega \tilde{O}^\dagger(\mathbf{r},\omega)e^{-i\omega t},
	\end{aligned}
	\right. \label{FT}
\end{align}
where $O \in \{a_s, a_{as}, \sigma_{23}^{(1)}, \sigma_{41}^{(1)}, F_{ij}\}$ and $\omega$ denotes the Fourier-frequency offset, corresponding to the Stokes detuning from its central frequency. Under this convention, the Fourier transform of the adjoint operator satisfies $\tilde{O}^\dagger(\mathbf{r},\omega)=[\tilde{O}(\mathbf{r},-\omega)]^\dagger$.

To resolve the transverse spatial structure, we expand the quantum fields and Langevin operators in the LG basis defined in Appendix~\ref{app:LGmode},
\begin{align}
	\left\{
	\begin{aligned}
		\tilde{a}_s(\mathbf{r}, \omega) &= \sum_{n} \tilde{c}_{s,n}(z, \omega) u_{n}(\mathbf{r}), \\
		\tilde{a}_{as}(\mathbf{r}, \omega) &= \sum_{n} \tilde{c}_{as,n}(z, \omega) \bar{u}_{n}(\mathbf{r}), \\
		\tilde{F}_{ij}(\mathbf{r}, \omega) &= \sum_{n} \tilde{f}_{ij,n}(z, \omega) u_{n}(\mathbf{r}),
	\end{aligned}
	\right. \label{LG expansion}
\end{align}
where \(n\equiv(p,l)\) denotes the composite transverse-mode index. The functions $u_n$ and $\bar{u}_n$ represent the Stokes and anti-Stokes LG modes, respectively, allowing for different wavelengths and propagation directions. The driving field co-propagates with the Stokes field, while the coupling field co-propagates with the anti-Stokes field. Throughout this work, the OAM index of each optical field is defined with respect to its own propagation direction. In the backward-SFWM geometry, with $+z$ along the Stokes direction in the common laboratory frame, the physical OAM indices $l_c$ and $l_{as}$ correspond to azimuthal phase factors $e^{-il_c\phi}$ and $e^{-il_{as}\phi}$, respectively. The Langevin operators are expanded in the Stokes LG basis, since this basis is complete on each transverse plane and does not restrict the spatial structure of the noise. The expansion preserves the full transverse field information when the complete LG basis is retained. The coefficients $\tilde{c}_{\mu,n}$ represent the mode-amplitude operators, and projection onto the LG basis yields coupled propagation equations indexed by $(p,l)$ rather than continuous transverse coordinates. Since the LG modes satisfy the paraxial wave equation
\begin{align}
	\left(\frac{\partial}{\partial z} - \frac{i}{2k}\nabla^2_{\bot}\right)u_{p,l}(\mathbf{r}) = 0,
	\label{eq:LG_paraxial}
\end{align}
substituting Eqs.~(\ref{FT}) and (\ref{LG expansion}) into Eqs.~(\ref{MSE1 s}) and (\ref{MSE1 as}), with the appropriate propagation direction for each field, eliminates the explicit diffraction terms, while diffraction and mode-dependent Gouy phases remain encoded in the $z$-dependent LG basis. Projection onto the corresponding orthonormal LG modes using Eq.~(\ref{LG_orthnormal}) then yields a coupled set of first-order differential equations,
\begin{align}
	\frac{\partial}{\partial z}
	\begin{bmatrix}
		\tilde{c}_{s,n'} \\
		\tilde{c}_{as,n'}^\dagger
	\end{bmatrix}
	=& \sum_n
	\begin{bmatrix}
		A_{n',n}(z,\omega) & B_{n',n}(z,\omega) \\
		C_{n',n}(z,\omega) & D_{n',n}(z,\omega)
	\end{bmatrix}
	\begin{bmatrix}
		\tilde{c}_{s,n} \\
		\tilde{c}_{as,n}^\dagger
	\end{bmatrix} \notag\\
	&+
	\begin{bmatrix}
		\sum_n\sum_{i,j} \alpha_{ij,n'n} \tilde{f}_{ij,n}(z,\omega) \\
		\sum_n\sum_{i,j} \beta_{ij,n'n} \tilde{f}_{ij,n}(z,\omega)
	\end{bmatrix}, \label{MSE2}
\end{align}
where
\begin{align}
	A_{n',n}(z,\omega) &= \iint_{-\infty}^{\infty} u^*_{n'} \chi_{A}(\mathbf{r}_\bot, z, \omega) u_n d^2\mathbf{r}_\bot, \\
	B_{n',n}(z,\omega) &= \iint_{-\infty}^{\infty} u^*_{n'} \chi_{B}(\mathbf{r}_\bot, z, \omega) \bar{u}_n^*d^2\mathbf{r}_\bot.
\end{align}
The remaining coefficients $C_{n',n}$, $D_{n',n}$, $\alpha_{ij,n'n}$, and $\beta_{ij,n'n}$ follow from analogous transverse overlap integrals. The effective susceptibilities $\chi_{A,B}$ and noise source distributions are derived analytically from the first-order solutions of the HLEs.

For numerical calculations, we truncate the LG basis to $m$ modes, labeled by $n=1,\ldots,m$, and assemble the field operators into the column vector $\Phi(z,\omega)=[\tilde{c}_{s,1},\ldots,\tilde{c}_{s,m},\tilde{c}_{as,1}^\dagger,\ldots,\tilde{c}_{as,m}^\dagger]^T$. The resulting propagation equations take the matrix form
\begin{align}
	\frac{\partial}{\partial z} \Phi(z,\omega) = \mathcal{H}(z, \omega) \Phi(z,\omega) + \mathcal{F}(z,\omega), \label{MSE3}
\end{align}
where $\mathcal{H}(z,\omega)$ is the $2m\times2m$ mode-coupling matrix and $\mathcal{F}(z,\omega)$ is the $2m$-component Langevin-noise vector constructed from Eq.~(\ref{MSE2}). To account for the longitudinal variation of the mode-coupling matrix, we divide the atomic medium into $J=50$ equal slices, with slice boundaries $z_j=jL/J$ ($j=0,\ldots,J$), and apply the first-order Magnus expansion \cite{Magnus} within each slice $j=0,\ldots,J-1$,
\begin{align}
	\Phi(z_{j+1}, \omega) &\simeq \underbrace{e^{\int_{z_j}^{z_{j+1}} \mathcal{H}(z',\omega) dz'}}_{\mathcal{M}_{j}(\omega)} \Phi(z_{j}, \omega) \notag \\
    &+ \int_{z_j}^{z_{j+1}} \underbrace{e^{\int_{z'}^{z_{j+1}} \mathcal{H}(z'',\omega) dz''}}_{\mathcal{N}_{j}(z',\omega)} \mathcal{F}(z', \omega) dz', \label{answer}
\end{align}
where $\mathcal{M}_j(\omega)$ and $\mathcal{N}_j(z',\omega)$ denote the local field-transfer matrix and noise-propagation Green's function, respectively. The full field-transfer matrix is obtained by composing the slice-wise propagators in propagation order, $\mathcal{M}(\omega)=\mathcal{M}_{J-1}(\omega)\cdots\mathcal{M}_{1}(\omega)\mathcal{M}_{0}(\omega)$. Under the reference conditions introduced in Sec.~\ref{sec:numerical_results}, increasing $J$ from 50 to 100 changes the total Stokes generation rate in the $l=p=0$ mode by only approximately $0.5\%$ in relative terms, confirming numerical convergence.

For backward SFWM, the Stokes and anti-Stokes fields propagate in opposite directions, with their vacuum inputs specified at $z=0$ and $z=L$, respectively. Following the boundary-condition treatment of Ref.~\cite{QFC2021}, Eq.~(\ref{answer}) is transformed into the corresponding input--output relation, expressing the output operators $\tilde{c}_{s,n}(L,\omega)$ and $\tilde{c}_{as,n}^\dagger(0,\omega)$ in terms of the vacuum inputs $\tilde{c}_{s,n}(0,\omega)$ and $\tilde{c}_{as,n}^\dagger(L,\omega)$, together with the propagated Langevin sources. The resulting input--output matrix is denoted by $\mathcal{M}^{(\mathrm{io})}(\omega)$.

The total Stokes photon generation rate $R_s$ is obtained by integrating the mean photon flux over the transverse plane at $z=L$,
\begin{align}
	&R_{s} = \frac{c}{L} \iint_{-\infty}^{\infty} d^2\mathbf{r}_\bot \left\langle \hat{a}^\dagger_{s}(\mathbf{r}_\bot, L, t) \hat{a}_{s}(\mathbf{r}_\bot, L, t) \right\rangle \notag \\
	&= \frac{c}{L} \iint_{-\infty}^{\infty} d\omega d\omega'e^{-i(\omega' + \omega)t} \sum_{n} \left\langle \tilde{c}_{s,n}^\dagger(L, \omega) \tilde{c}_{s,n}(L, \omega') \right\rangle. \label{generation_rate_eq}
\end{align}
The generation rate for the anti-Stokes field, $R_{as}$, is evaluated in an identical manner at its corresponding output boundary. For stationary fields, the two-frequency correlation satisfies $\langle\tilde{c}_{s,n}^\dagger(L,\omega)\tilde{c}_{s,n}(L,\omega')\rangle\propto\delta(\omega+\omega')$ under the Fourier convention of Eq.~(\ref{FT}), reducing the double frequency integral to a single spectral integral. Using the input--output relations and the commutation properties in Appendix~\ref{app:CR}, we obtain the mode-resolved Stokes generation rate,
\begin{align}
	R_{s}^{(n)} &= \frac{c}{L} \iint_{-\infty}^{\infty} d\omega d\omega'e^{-i(\omega' + \omega)t} \left\langle \tilde{c}_{s,n}^\dagger(L, \omega) \tilde{c}_{s,n}(L, \omega') \right\rangle \notag \\
	&=\frac{1}{2\pi}\int_{-\infty}^{\infty} d\omega
	\left[
		\sum_{n'=1}^{m}
		\left\lvert \mathcal{M}^{(\mathrm{io})}_{n,m+n'}(\omega)\right\rvert^2
		+\mathcal{S}_{s}^{(n)}(\omega)
		\right],
\end{align}
where the first term describes spontaneous photon-pair generation through the coherent FWM interaction, while $\mathcal{S}_{s}^{(n)}$ represents the Langevin-noise contribution obtained from the noise Green's function and diffusion correlations. To quantitatively evaluate the pairing ratio of the generated biphoton state, we define the mode-resolved pairing ratio $r_{s}^{(n)}$ as the ratio of the correlated photon generation rate to the total photon generation rate in mode $n$. This ratio characterizes the paired-photon contribution within each Stokes LG mode under the decomposition discussed in Ref.~\cite{Lab1}. The spatially dependent atomic response and multimode coupling are evaluated numerically to obtain the generation rates and pairing ratios.

To characterize the non-classical nature of the generated field, we first consider the normally ordered second-order correlation of the Stokes and anti-Stokes quantum fields \cite{G2theory},
\begin{equation}
	\begin{aligned}
		G_{s,as}^{(2)}(\mathbf{r}_s,\mathbf{r}_{as};\tau)
		&=\big\langle
			\hat{a}_s^\dagger(\mathbf{r}_s,t)
			\hat{a}_{as}^\dagger(\mathbf{r}_{as},t')\\
		&\quad
			\hat{a}_{as}(\mathbf{r}_{as},t')
			\hat{a}_s(\mathbf{r}_s,t)
			\big\rangle,
	\end{aligned}
	\label{g2 spatial}
\end{equation}
where $\tau = t' - t$ is the relative delay between the detected Stokes and anti-Stokes photons. Here, $\mathbf{r}_s$ and $\mathbf{r}_{as}$ denote the respective output positions. The Stokes field is evaluated at $z=L$, while the anti-Stokes field is evaluated at $z=L$ or $z=0$ for forward or backward SFWM, respectively. Using the LG-mode expansion in Eq.~(\ref{LG expansion}) and Gaussian moment factorization for the zero-mean SFWM fields with vanishing first-order mutual coherence, the normalized cross-correlation for a selected pair of LG modes $(n,n')$ is given by
\begin{equation}
		g_{s,n;as,n'}^{(2)}(\tau)
		=1+\frac{|\mathcal{G}_{nn'}(\tau)|^2}
		{N_{s,n}N_{as,n'}}.
	\label{g2 def}
\end{equation}
Here, $N_{\mu,n}=\langle\hat{c}_{\mu,n}^\dagger\hat{c}_{\mu,n}\rangle$ denotes the mean photon number in the corresponding LG mode, and $\mathcal{G}_{nn'}(\tau)=\langle\hat{c}_{s,n}^\dagger(L,t)\hat{c}_{as,n'}^\dagger(z_{as},t+\tau)\rangle$ is the biphoton correlation amplitude. The modal photon numbers include both correlated photon generation and Langevin-noise contributions. The effects of higher-order radial modes under spiral-phase projection are considered separately in Sec.~\ref{sec:numerical_results}.


\section{Numerical Results and Physical Implications}
\label{sec:numerical_results}

In this section, we numerically evaluate the analytical framework established in the previous section to investigate the multimode biphoton dynamics. While the theoretical LG mode expansion involves an infinite-dimensional Hilbert space, practical numerical implementation necessitates truncating the basis to a finite number of modes. All numerical calculations include radial modes up to \(p=60\), except for Fig.~\ref{fig:5}(f), where the basis is extended to \(p=120\) to ensure the accuracy of the contributions summed up to \(p=60\). Under the reference conditions introduced below, increasing the truncation limit from \(p=30\) to \(p=60\) changes the Stokes generation rate of the \(p=0\) mode by approximately $0.8\%$. Furthermore, guided by our experimental configurations, all simulations discussed hereafter use a backward-propagating SFWM geometry unless explicitly stated otherwise.

\FigTwo

Given the multidimensional parameter space governing biphoton generation, we define a common set of reference parameters matching the experimental conditions described in Sec.~\ref{sec:experiment}, except for the coupling-beam waist. These parameters remain fixed unless otherwise specified. The driving and coupling fields are characterized by peak Rabi frequencies of $\Omega_d = 1.84\Gamma$ and $\Omega_c = 5.12\Gamma$, respectively, where $\Gamma$ denotes the natural linewidth of the $^{87}\mathrm{Rb}$ atomic transition. The single-photon detunings are $\Delta_d = 10\Gamma$ and $\Delta_c = 0$, and the ground-state decoherence rate is $\gamma_{21} = 0.001\Gamma$. The beam waists of the driving and coupling fields are $w_d = w_c = 125~\mu\mathrm{m}$, compared with the experimental coupling waist of $155~\mu\mathrm{m}$, while the transverse projection waists of the Stokes and anti-Stokes collection modes are fixed at $w_{col} = 135~\mu\mathrm{m}$. All pump and collection waist planes are located at the center of the atomic ensemble. Unless otherwise specified, comparisons among different OAM indices $l$ are restricted to the $p=0$ radial components. Higher-order radial contributions are examined separately in the radial-mode distribution and spiral-phase projection analyses below. The atomic medium is modeled with a longitudinal length of $L=4$ mm and an OD of 45, assuming a uniform atomic distribution. For the backward geometry, the longitudinal phase mismatch is set to $\Delta kL \simeq 0.45\pi$, accounting for the longitudinal wave-vector projections at the experimental collection angle of $1.7^\circ$ (see Sec.~\ref{sec:experiment}).


\subsection{Comparison with simplified multimode models}

We first compare the predictions of our 3D-HLE model with those of two simplified approaches, namely the mode-overlap integral model (MOI) \cite{OAM3,OAM4,OAM5} and the third-order nonlinear multimode model (TNM) \cite{OAMT4}. We examine the predicted Stokes-photon generation rates for LG modes with radial index $p=0$ as functions of the azimuthal index $l$ for different pump waists and OD. Hereafter, the term pump fields collectively refers to the classical driving and coupling fields. Since the purpose of this comparison is to examine the relative OAM-mode distribution rather than the absolute photon-generation rate, the spectra obtained from each model are normalized to their respective $l=0$ values. To formally quantify the spectral spread of the generated OAM modes, we introduce the OAM bandwidth metric, $\Delta_{l}$, defined as
\begin{align}
	\Delta_{l} = \sqrt{\frac{\sum_l l^2{R}_{s}^{(l)}}{\sum_l {R}_{s}^{(l)}}}.
\end{align}
Here, $R_s^{(l)}$ denotes the Stokes generation rate associated with OAM index $l$ in the distribution under consideration, with $R_s^{(l)}=R_s^{(p=0,l)}$ for the present comparison. The sums include both positive and negative $l$, and $\Delta_l$ coincides with the standard deviation for spectra symmetric about $l=0$. For sufficiently broad OAM spectra exhibiting approximately exponential decay, $\Delta_l$ is evaluated from an exponential fit to the calculated generation rates, in agreement with direct summation.

As shown in Fig.~\ref{fig:2}(a), all three models predict a decrease in the generation rate with increasing $|l|$. Higher-order modes possess a larger characteristic transverse radius and therefore exhibit a reduced spatial overlap with finite-width pump beams. Consequently, the effective nonlinear interaction experienced by these modes becomes weaker. Increasing the waists of the pump fields broadens the OAM spectrum and leads to a pronounced increase in $\Delta_{l}$ [Figs.~\ref{fig:2}(b) and \ref{fig:2}(c)]. As the pump beams become broader, their transverse profiles overlap more effectively with LG modes having larger values of $|l|$, thereby reducing the relative suppression of these modes and increasing their contributions to the normalized OAM spectrum.

Despite this common qualitative behavior, quantitative differences arise among the three models. The MOI model exhibits the largest deviation from the 3D-HLE result. This is expected because the MOI approach describes the OAM spectrum primarily through transverse spatial overlap without incorporating the atomic medium response. It therefore provides only a limited description of the multimode nonlinear dynamics. In contrast, the TNM model closely reproduces the 3D-HLE predictions across the investigated pump waists, yielding nearly identical normalized OAM distributions and $\Delta_l$ values. Despite neglecting propagation-induced spatial-mode coupling and Langevin noise, the TNM yields normalized OAM spectra comparable to those of the 3D-HLE model under the conditions considered.

We next examine the dependence on OD. As shown in Figs.~\ref{fig:2}(d) and \ref{fig:2}(e), both the 3D-HLE and TNM models predict only a slight reduction in $\Delta_l$ with increasing OD, exhibiting nearly identical trends. Since the MOI model contains no atomic medium parameters, the MOI results shown in the two panels are identical. Moreover, the change in $\Delta_{l}$ induced by varying OD is much smaller than that resulting from variations in the pump waists. These results suggest that the transverse profiles of the pump fields provide the dominant control over the OAM bandwidth under the present conditions, while the OD produces a weak redistribution of the OAM modes.

Beyond the relative OAM distribution, the present model explicitly retains Langevin-noise contributions and therefore predicts absolute singles rates, pairing ratios, and temporal correlation backgrounds. These observables are not provided by the MOI and TNM implementations compared here.


\subsection{Control of OAM spectra and mode-resolved pairing ratios}

For coaxial Gaussian pump fields, the OAM spectrum is symmetric about $l=0$, with $R_{s}^{(l)}=R_{s}^{(-l)}$. We therefore display only non-negative $l$ values unless this symmetry is broken, while retaining both signs in the calculation of $\Delta_l$.

\FigThree

To identify the individual roles of the two fields, we now vary $w_d$ and $w_c$ independently while keeping their peak Rabi frequencies fixed, focusing on the fundamental radial LG modes $(p=0)$. Figures~\ref{fig:2}(f) and \ref{fig:2}(g) show that increasing $w_d$ enhances Stokes-photon generation in modes with larger $|l|$ and broadens the OAM spectrum, whereas varying $w_c$ has a much weaker effect. This contrast reflects the distinct roles of the two pump fields in SFWM. The driving field initiates off-resonant Raman excitation and determines the transverse region of Stokes-photon generation, while the coupling field primarily governs the EIT response and anti-Stokes propagation \cite{HLE2}. Consequently, a broader driving beam improves the spatial overlap with higher-order LG modes. However, when the coupling field becomes sufficiently weak or narrow, reduced EIT transmission and enhanced anti-Stokes absorption can also modify the OAM distribution.

Although $w_c$ has only a weak influence on the OAM bandwidth, it plays an important role in preserving the photon-pair correlations. Figure~\ref{fig:3}(a) shows that the Stokes pairing ratio $r_{s}^{(n)}$ decreases for modes with larger $|l|$. These modes extend farther from the beam axis and experience a weaker effective coupling field, reducing EIT protection and increasing anti-Stokes absorption. Because the Stokes photon has already been emitted, the loss of its anti-Stokes partner reduces $r_s^{(n)}$. Increasing $w_c$ maintains EIT over a broader transverse region and thereby enhances $r_{s}^{(n)}$, particularly for modes with larger $|l|$. In contrast, the anti-Stokes pairing ratio $r_{as}^{(n)}$ in Fig.~\ref{fig:3}(b) depends only weakly on $w_c$, as changes in EIT transmission affect both paired and unpaired anti-Stokes photons. The slight decrease observed at larger $w_c$ is associated with an additional off-resonant noise contribution discussed in Appendix~\ref{app:noise}.

The dependence on $w_d$ is qualitatively different. Figures~\ref{fig:3}(c) and \ref{fig:3}(d) show that increasing $w_d$ reduces $r_{s}^{(n)}$ for modes with larger $|l|$, whereas $r_{as}^{(n)}$ increases. At a fixed peak driving Rabi frequency, a broader driving beam extends Raman excitation to larger transverse radii and enhances Stokes-photon generation in higher-order modes. Consequently, more Stokes photons are generated in regions where the coupling field provides insufficient EIT protection for their anti-Stokes partners, reducing $r_s^{(n)}$. The increase in $r_{as}^{(n)}$ may arise from improved spatial overlap between the broadened driving field and the region of efficient EIT transmission, leading to a relative enhancement of correlated anti-Stokes generation over the uncorrelated background.

\FigFour

When both pump waists are varied simultaneously, their combined effects on the pairing ratios become evident. Figures~\ref{fig:3}(e) and \ref{fig:3}(f) show that increasing both pump waists enhances $r_{s}^{(n)}$ and $r_{as}^{(n)}$ for modes with larger $|l|$, making their OAM dependence less pronounced. Although varying the two waists separately can produce opposing trends, increasing them together improves the pairing ratios of higher-order OAM modes.

We next examine the influence of the peak Rabi frequencies on the OAM spectrum. Figures~\ref{fig:4}(a) and \ref{fig:4}(b) show that varying $\Omega_{d}$ or $\Omega_{c}$ from one-half to twice its reference value changes $\Delta_{l}$ only slightly, increasing it by approximately $0.09$ for $\Omega_{d}$ and decreasing it by approximately $0.02$ for $\Omega_{c}$. Unlike varying the pump waists, changing a peak Rabi frequency modifies the interaction strength without altering the transverse profile of the corresponding pump field. The resulting redistribution among LG modes is therefore weak over the parameter range considered. Together with the weak OD dependence discussed above, these results show that the OAM bandwidth is governed primarily by the transverse pump geometry, although the Rabi frequencies and OD remain important for the absolute photon generation rates and pairing ratios.

Although the OAM distribution is only weakly affected, the mode-resolved pairing ratios exhibit a more pronounced parameter dependence. When $\Omega_{d}$ is varied, both $r_{s}^{(n)}$ and $r_{as}^{(n)}$ remain nearly unchanged over most of the investigated range, as shown in Figs.~\ref{fig:4}(c) and \ref{fig:4}(d). This behavior differs markedly from that obtained by varying $w_d$. Increasing $w_d$ redistributes the excitation strength among different spatial modes, whereas increasing $\Omega_{d}$ preserves the transverse profile and primarily rescales the interaction strength experienced by all modes. Small residual changes in the pairing ratios at large $\Omega_{d}$ are associated with the additional noise channel discussed in Appendix~\ref{app:noise}.

The dependence on $\Omega_{c}$ is qualitatively similar to that obtained by varying $w_c$, as shown in Figs.~\ref{fig:4}(e) and \ref{fig:4}(f). Reducing either the coupling strength or the coupling-beam waist lowers the effective coupling experienced by the higher-order modes. The resulting weakening of EIT protection enhances anti-Stokes absorption and reduces $r_{s}^{(n)}$ for modes with larger $|l|$, consistent with Fig.~\ref{fig:3}(a). For $r_{as}^{(n)}$, the same additional noise channel discussed in Appendix~\ref{app:noise} contributes to a trend similar to that in Fig.~\ref{fig:3}(b).

The OD dependence is qualitatively different. For the Stokes field, Fig.~\ref{fig:5}(a) shows stronger mode dependence at larger OD, as increased anti-Stokes absorption in regions of weak EIT protection preferentially reduces $r_{s}^{(n)}$ for high-order modes. Figure~\ref{fig:5}(b) shows that decreasing the OD leads to a substantial reduction in $r_{as}^{(n)}$. This behavior is consistent with the reduced stimulated Raman contribution at lower OD \cite{Lab1}, which lowers the correlated fraction of the anti-Stokes emission.

\FigFive

The OAM bandwidth can also be engineered by modifying the spatial modes of the pump fields. We first consider driving and coupling fields carrying the same OAM index with respect to their respective propagation directions, $l_d=l_c$, where $l_d$ and $l_c$ denote the OAM indices of the driving and coupling fields, respectively. Because the coupling field propagates opposite to the driving field, its OAM has the opposite sign when expressed with respect to the common $+z$ laboratory axis. The net pump OAM therefore remains zero. For a meaningful comparison with the Gaussian-pump case, the pump fields are normalized to have the same integrated transverse intensity, so that the power of each pump remains fixed while only its spatial profile changes. Introducing nonzero OAM in both pump fields substantially modifies the transverse intensity distribution of the nonlinear interaction, thereby leading to an increased $\Delta_{l}$, as shown in Fig.~\ref{fig:5}(c). In particular, the intensity maxima of the pump fields are displaced away from the optical axis, increasing their overlap with higher-order OAM modes and thereby broadening the generated spectrum. When the pump indices are further increased to $l_d=l_c=2$, the maximum generation rate can shift away from the $l=0$ channel.

We next consider configurations in which only one of the pump fields carries OAM, such that the total pump OAM is nonzero. When the driving field is prepared in the $\mathrm{LG}^{p=0}_{l=1}$ mode while the coupling field remains Gaussian, the generated OAM spectrum becomes asymmetric and shifts according to angular-momentum conservation. Figure~\ref{fig:5}(d) shows that the dominant correlated channels include $(l_s,l_{as})=(1,0)$ and $(0,-1)$, where $l_s$ and $l_{as}$ denote the Stokes and anti-Stokes OAM indices with respect to their propagation directions. Such a distribution may be advantageous for preparing two-dimensional OAM-entangled states, since it suppresses the otherwise dominant central channel. We note that the generation rates shown here include only the correlated photon-pair contribution. The resulting Stokes OAM spectrum resembles that for $l_d=l_c=1$ in Fig.~\ref{fig:5}(c), consistent with the dominant influence of the driving-field transverse profile. In contrast, when only the coupling field carries OAM, for example $l_c=-1$, the overall spectral envelope remains much closer to that obtained with Gaussian pump fields, as shown in Fig.~\ref{fig:5}(e).

Figures~\ref{fig:5}(d) and \ref{fig:5}(e) display only the $p=0$ components, and therefore show an apparent imbalance between the Stokes and anti-Stokes photon generation rates. For correlated photon pairs satisfying OAM conservation, the Stokes and anti-Stokes photons occupy different azimuthal modes in this case. Because LG modes with different $l$ can have different radial mode decompositions under the same generation and collection conditions, the correlated photons need not carry equal weights within the restricted $p=0$ subspace. The missing contribution is therefore not necessarily lost, but can instead be redistributed into higher-order radial modes. For the configuration in Fig.~\ref{fig:5}(e), summing over radial modes up to $p=60$ brings the correlated Stokes and anti-Stokes rates substantially closer, as shown in Fig.~\ref{fig:5}(f). A small residual difference nevertheless remains within the truncated basis. These results indicate that an analysis restricted to the $p=0$ subspace can provide an incomplete description of the pair correlations when the two photons occupy different OAM modes. The redistribution among radial modes is therefore expected to have a direct impact on the experimentally measured collection efficiency.


\subsection{Radial-mode structure and propagation-geometry effects}

The preceding discussion has focused primarily on the $p=0$ subspace. However, higher-order radial modes can contribute substantially to SFWM and may exceed the $p=0$ contribution for certain OAM channels. We therefore examine the radial-mode distributions and the effects of propagation geometry on mode-resolved pairing ratios.

\FigSix

Figure~\ref{fig:6}(a) shows the correlated Stokes photon generation rate resolved in both the azimuthal index $l$ and radial index $p$ under the reference conditions. Since the generation rate varies strongly with $l$, the $p$-mode distribution for each $l$ is normalized to its maximum value. This normalization highlights differences in radial-mode composition among OAM channels. As $|l|$ increases, the dominant contribution shifts toward higher $p$. For a fixed LG-basis waist, higher-order OAM modes possess larger characteristic radii. Because the finite pump profiles confine SFWM generation to a smaller transverse region, the generated field can be more radially localized than the corresponding LG mode with $p=0$. Representing this field in a fixed-waist LG basis then requires contributions from higher radial orders. The resulting radial-mode weights also depend on the collection-mode waist, since changing the projection basis can redistribute the modal amplitudes without changing the underlying generated field. Consequently, the apparent radial-mode crosstalk depends not only on the SFWM process but also on the spatial basis used for projection and detection.

The role of the pump geometry can be seen more directly by increasing the driving and coupling waists. When both pump waists are doubled to $250~\mu\mathrm{m}$, the dominant radial components of the high-$|l|$ modes shift toward lower $p$, as shown in Fig.~\ref{fig:6}(b). A broader pump profile reduces the radial confinement imposed on the nonlinear interaction, allowing the generated high-order OAM fields to more closely match the transverse scale of the corresponding low-$p$ LG modes. With both waists increased to $500~\mu\mathrm{m}$, the influence of transverse pump confinement decreases further [Fig.~\ref{fig:6}(c)], and the resulting radial-mode distributions become much more similar for different values of $l$. This comparison shows that the observed $p$-mode structure is strongly determined by the relative spatial scales of the pump and collection modes.

We next examine the effect of propagation geometry on biphoton correlations. Figures~\ref{fig:6}(d) and \ref{fig:6}(e) compare the mode-resolved Stokes pairing ratio $r_{s}^{(n)}$ for backward- and forward-propagating SFWM. Both calculations use $w_d=w_c=500~\mu\mathrm{m}$ to reduce mode-dependent transverse confinement effects. In the forward configuration, $r_{s}^{(n)}$ progressively decreases with increasing radial or azimuthal mode order, whereas in the backward configuration the pairing ratio remains substantially more uniform across the multimode space.

A possible contribution to this geometry dependence comes from the Gouy phases accumulated by the interacting spatial modes. For an LG mode, the Gouy phase scales with the mode order $2p+|l|+1$ \cite{OAM5}. Consequently, higher-order modes acquire a larger propagation-dependent phase. In the backward geometry, the opposite propagation directions of the Stokes and anti-Stokes fields, together with those of the driving and coupling fields, can lead to substantial cancellation of the Gouy-phase contributions in the overall SFWM phase-matching condition. The resulting longitudinal phase matching is therefore less sensitive to the transverse mode order. In the forward geometry considered here, the Gouy-phase contributions of the Stokes and anti-Stokes fields add constructively rather than canceling each other. This accumulation introduces an additional mode-dependent longitudinal phase mismatch, which becomes increasingly significant for higher-order spatial modes. The detrimental effect of phase mismatch on the correlated biphoton generation efficiency has been discussed in detail in Ref.~\cite{Lab3}. Consequently, higher-order spatial modes may exhibit reduced correlated generation, consistent with the observed reduction in $r_{s}^{(n)}$. The anti-Stokes pairing ratio exhibits the same dependence and is therefore not shown separately.

The forward and backward configurations should therefore not be regarded as equivalent from the perspective of spatial multimode generation. The results suggest that the balance between conventional longitudinal phase matching and mode-dependent Gouy-phase effects can differ between the two geometries. Optimizing the propagation geometry therefore requires consideration of both longitudinal phase matching and the preservation of correlations across higher-order spatial modes.


\subsection{Spiral-phase projection and radial-mode crosstalk}

To connect the theoretical mode decomposition with experimentally measured OAM spectra, the projection process must be treated explicitly. In most OAM experiments, mode analysis is performed using phase-only modulation, in which a spiral phase is applied to convert a target azimuthal mode to $l=0$ before coupling the field into a single-mode spatial filter \cite{SPP}. This procedure removes the azimuthal phase winding but does not, in general, transform the field into a pure Gaussian mode, because LG modes with different $l$ values also possess different radial profiles. As a result, applying only the conjugate spiral phase to an $\mathrm{LG}^{p=p_0}_{l=l_0}$ mode generally generates a superposition of radial modes in the $l=0$ subspace,
\begin{align}
	e^{-il_0\phi} \mathrm{LG}^{p=p_0}_{l=l_0}
	= \sum_{n=0}^{\infty}
	\mathcal{C}_n^{(p_0,l_0)} \mathrm{LG}^{p=n}_{l=0},
	\label{eq:spiral_projection}
\end{align}
where $\mathcal{C}_n^{(p_0,l_0)}$ denotes the projection amplitude onto the $n$-th radial mode after removal of the azimuthal phase. The phase-corrected field therefore contains contributions from multiple radial modes rather than exclusively from $p=0$. Subsequent Gaussian-mode detection selects only the component overlapping with the $l=0$, $p=0$ collection mode.

\FigSeven

Figure~\ref{fig:6}(f) shows the projection probability \(|\mathcal{C}_0^{(p_0,l_0)}|^2\) for an input \(\mathrm{LG}_{l_0}^{p_0}\) mode to couple into the Gaussian detection mode after spiral-phase projection. The horizontal and vertical axes denote the input azimuthal index \(l_0\) and radial index \(p_0\), respectively. The plotted value therefore represents the overlap probability of each input $(l_0,p_0)$ mode with the detected $\mathrm{LG}^{p=0}_{l=0}$ mode after the spiral-phase projection, independent of its SFWM generation rate. As the input OAM order increases, the projection probability of the original $p_0=0$ input mode decreases substantially, while higher-order input radial modes can retain appreciable overlap with the detected Gaussian mode. The detected OAM spectrum therefore depends on both the projection coefficients and the underlying radial-mode structure of the SFWM field.

The preceding analysis of the OAM spectrum was based primarily on the $p=0$ components. To evaluate the experimentally observed OAM distribution more realistically, we therefore recalculate the detected generation rates by accounting for the radial-mode contributions under spiral-phase projection. Under the reference conditions, as shown in Fig.~\ref{fig:7}(a), the detected rates of the higher-order $l$ modes are enhanced relative to the $p=0$ prediction because the additional contributions from $p>0$ modes increasingly outweigh the projection loss of the $p=0$ component. This enhancement becomes more pronounced for larger $|l|$, broadening the detected OAM spectrum and increasing $\Delta_{l}$. A qualitatively different behavior is observed when the pump waists are increased to four times their reference values, as shown in Fig.~\ref{fig:7}(b). In this regime, the spiral-phase-projected spectrum yields a smaller $\Delta_{l}$ than the corresponding $p=0$ distribution. As demonstrated in Fig.~\ref{fig:6}(c), sufficiently broad pump fields produce radial-mode distributions that are concentrated in the $p=0$ component for nearly all $l$ orders. With negligible contributions from higher radial modes, the decreasing projection probability of the input $p=0$ mode at larger $|l|$ preferentially suppresses the higher-order OAM channels, resulting in a narrower detected spectrum.

These contrasting trends demonstrate that spiral-phase projection does not introduce a universal broadening or narrowing of the OAM distribution. Instead, its effect depends on the radial-mode composition of the SFWM field. Accounting for this radial-mode-dependent projection is therefore essential for a quantitative comparison between the theoretical LG-mode spectrum and experimentally measured OAM distributions, particularly for higher-order OAM modes.


\subsection{Spatial-mode effects on biphoton temporal correlations}

The cross-correlation function $g^{(2)}_{s,as}(\tau)$ is one of the most direct observables for characterizing SFWM biphotons. A key advantage of the present open-system model is that it explicitly includes both the correlated biphoton contribution and the uncorrelated noise background, allowing the correlation contrast of $g^{(2)}_{s,as}(\tau)$ to be predicted on a mode-resolved basis. In the following, we use the normalized cross-correlation function to examine its temporal dependence for different OAM modes under the reference conditions.

We first consider LG modes with $p=0$, as shown in Fig.~\ref{fig:7}(c). Although the photon generation rates vary strongly with $l$, the peak values of $g^{(2)}_{s,as}(\tau)$ remain relatively similar across the different OAM modes. The more pronounced difference appears in the biphoton temporal width. As $|l|$ increases, the spatial extent of the mode increases, reducing the effective atom--field coupling. The resulting reduction in EIT bandwidth increases the slow-light delay of the anti-Stokes photons and broadens the biphoton temporal waveform. The lower generation rates of modes with larger $|l|$ and $p=0$ are therefore accompanied primarily by longer delays and broader temporal waveforms rather than by a drastic change in the normalized correlation peak.

\FigEight

The $p=0$ result, however, represents an idealized mode projection. As discussed in the preceding section, phase-only OAM detection generally mixes multiple radial modes, particularly for nonzero $|l|$. We therefore also evaluate $g^{(2)}_{s,as}(\tau)$ under spiral-phase projection by including coherent radial-mode contributions, as shown in Fig.~\ref{fig:7}(d). After this projection correction, the peak value of $g^{(2)}_{s,as}(\tau)$ decreases progressively with increasing $|l|$. The coherent radial-mode contributions modify both the correlated biphoton signal and the detected photon flux. Under the present conditions, the relative increase in the detected background exceeds that of the correlated contribution, reducing the normalized correlation contrast. At larger $|l|$, spiral-phase projection also suppresses the temporal broadening predicted for $p=0$. While these weakly generated components exhibit long temporal tails, higher-order radial modes contribute appreciably to the detected signal. Their different spatial coupling and propagation characteristics result in shorter delays and narrower temporal waveforms.

The dependence on the pump waists further supports this interpretation. As the pump waists are increased, the difference in the effective coupling strength experienced by low- and high-order OAM modes is reduced. Consequently, the mode dependence of the biphoton delay time becomes weaker, as shown in Fig.~\ref{fig:7}(e). For pump waists four times larger than the reference value, the temporal envelopes of different $l$ modes become nearly identical in width. Nevertheless, the correlation peaks remain lower for modes with larger $|l|$, as the coherent radial-mode contributions can still reduce the normalized correlation contrast after spiral-phase projection.

We finally compare the present 3D model with the 1D model commonly employed in theoretical treatments of atomic SFWM \cite{Lab1}. Because the 1D model neglects the transverse spatial degrees of freedom, it cannot describe the relative generation rates or coupling among different spatial modes. It is typically used to predict the temporal correlation of a single effective collection mode, most commonly the Gaussian mode with $l=p=0$. Within such a description, the transverse Gaussian profiles of the pump fields are replaced by spatially uniform Rabi frequencies. For finite pump and collection waists, the effect of transverse averaging can be approximately incorporated through a phenomenological scaling factor applied to the peak Rabi frequency.

When the pump beams are sufficiently broad compared with the collection mode, the pump intensity is nearly uniform over the relevant transverse region. Figure~\ref{fig:8}(a) shows that when the pump waists are $\approx 7.4$ times the collection waist, the 1D and 3D models yield nearly identical temporal correlation functions without requiring a significant correction to the peak Rabi frequency. For the narrower pump waists of $125~\mu\mathrm{m}$ in Fig.~\ref{fig:8}(b), the transverse variation of the pump field can still be approximately represented within the 1D model by using an effective Rabi frequency. In our calculation, a scaling factor of $0.8485$ applied to the Gaussian peak value produces a temporal correlation function that closely reproduces the corresponding 3D model. This factor effectively accounts for the transverse averaging over the collection mode. These results show that the 1D approximation remains accurate for sufficiently broad pump beams, while an effective Rabi-frequency rescaling can reproduce the temporal correlation for finite pump waists under specific conditions. However, such a rescaling does not explicitly capture transverse diffraction or propagation-induced spatial-mode coupling.

Nevertheless, systematic differences between the 1D and 3D models remain. Under the reference conditions, the peak values of $g_{s,as}^{(2)}(\tau)$ already differ by approximately $10\%$. The agreement improves considerably when the effects of atomic dispersion are reduced. At low OD, the 3D model with pump waists much larger than the collection waist nearly overlaps with the 1D result, as shown in Fig.~\ref{fig:8}(c). For comparable pump and collection waists, however, residual differences remain [Fig.~\ref{fig:8}(d)]. A similar trend is observed for a sufficiently strong coupling field in Figs.~\ref{fig:8}(e) and \ref{fig:8}(f). In both cases, the broad-pump configuration approaches the plane-wave limit over the collection region and reproduces the 1D temporal waveform with high accuracy. For narrower pump beams, the weak oscillatory structure appearing in the tail of the 1D correlation function is suppressed in the 3D model.

This agreement, however, deteriorates at larger OD or weaker coupling field, as shown in Figs.~\ref{fig:8}(g)--(j). Under these conditions, appreciable discrepancies remain even when the pump field is substantially broader than the collection mode. This indicates that transverse intensity inhomogeneity of the incident pump fields is not the only source of deviation from the 1D model. Increasing OD enhances the accumulated dispersive effects, while decreasing $\Omega_c$ increases the slow-light delay, potentially increasing the importance of transverse propagation effects. In the full 3D description, diffraction and the spatially dependent atomic response are treated throughout the propagation, whereas the 1D model assumes a plane-wave-like field with no transverse evolution.

The phenomenological correction to the Rabi frequency can account for the average transverse intensity experienced by the collection mode, but it does not explicitly capture these propagation-dependent spatial effects. The validity of the 1D approximation therefore requires not only a sufficiently uniform pump profile over the detection region, but also negligible effects of transverse evolution on the detected temporal correlations.


\subsection{Collection-waist dependence and approximate transverse scaling}

In all preceding calculations, the Stokes and anti-Stokes collection waists were fixed at $w_{col}=135~\mu\mathrm{m}$, corresponding to the collection conditions used in our experiment. We now investigate how the collection-mode waist affects the multimode properties of the generated biphotons. When varying the pump waists in this section, the peak field amplitudes, and hence the on-axis Rabi frequencies, are kept fixed rather than the total pump powers.

The numerical results reveal an approximate scaling behavior governed primarily by the ratio between the pump and collection waists. When the pump and collection waists are scaled while maintaining the same ratio, the OAM bandwidth $\Delta_{l}$, biphoton generation rates, and temporal correlation functions remain similar. Figures~\ref{fig:9}(a) and \ref{fig:9}(b) illustrate this behavior by varying the collection waist at fixed pump waist and vice versa. Configurations with the same pump-to-collection waist ratio yield nearly identical $\Delta_{l}$ and Stokes photon generation rates for $l=0$, with only small residual differences. Spiral-phase projection is not included in this comparison, since the purpose is to isolate the intrinsic spatial-mode dependence of the SFWM process.

\FigNine

This behavior can be regarded as an approximate transverse scale invariance of the multimode interaction. Rescaling the pump and collection modes by the same factor largely preserves their normalized transverse overlap and thus the relative coupling among the LG modes. This invariance, however, is not exact because propagation introduces a longitudinal length scale through the Rayleigh range. Figure~\ref{fig:9}(c) shows the case $w_{pump}/w_{col}=1$. Although the generation rate remains nearly unchanged over a broad range of waists, it decreases rapidly when the waists fall below approximately $75~\mu\mathrm{m}$ under the reference conditions. For tightly focused beams, the Rayleigh range decreases, enhancing diffraction and mode-dependent Gouy-phase accumulation over the atomic-medium length, particularly for higher-order LG modes. Consequently, two configurations with the same transverse waist ratio no longer experience equivalent spatial evolution inside the ensemble.

This interpretation is supported by reducing the medium length to $0.1L$ at fixed OD. The onset of the generation-rate reduction shifts to substantially smaller waists, consistent with the reduced diffraction accumulated over the shorter propagation distance. Thus, the approximate scaling behavior is preserved as long as the relative transverse geometry is maintained and diffraction effects remain sufficiently weak over the length of the atomic medium.

The same behavior can also be interpreted in terms of the angular content of the LG-mode basis. For a given wavelength, the characteristic divergence of an $\mathrm{LG}^p_l$ mode with waist $w_0$ increases approximately with its spatial mode order as \cite{divergence}
\begin{align}
	\theta_{p,l} \propto \frac{\sqrt{2p+|l|+1}}{w_0}. \label{eq:LG_divergence}
\end{align}
Higher-order radial and azimuthal modes therefore occupy progressively larger transverse angular ranges. Increasing the overall spatial scale reduces the divergence associated with a given mode order and can allow higher-order radial and azimuthal modes to remain within the angular range effectively supported by the interaction. Accordingly, the increased transverse extent and pump power associated with a larger beam do not necessarily lead to a higher generation rate in a particular low-order mode. Instead, the generated field may contain appreciable contributions from a broader range of radial and azimuthal modes.

Conversely, when the pump waist becomes small, the divergence of high-order radial modes increases rapidly and can become unfavorable for efficient interaction over the finite medium length. This behavior is illustrated in Fig.~\ref{fig:9}(d), where we compare the Stokes photon generation rates of different radial modes for $l=0$ at two waist scales while keeping the pump-to-collection waist ratio fixed at $w_{pump}/w_{col}=4$. At the smaller waist scale, the generation rates decrease sharply at high $p$, producing an effective radial-mode cutoff. This trend is consistent with the increasing divergence of high-order LG modes and indicates that the approximate transverse scale invariance breaks down as diffraction becomes significant over the interaction length.

This interpretation also accounts for the small deviation observed in Fig.~\ref{fig:9}(a). At large $w_{pump}/w_{col}$, the values of $\Delta_{l}$ obtained by decreasing the collection waist at fixed $w_{pump}$ are slightly smaller than those obtained by increasing the pump waist at fixed $w_{col}$. In the former case, the absolute spatial scales become sufficiently small that diffraction can suppress the generation of higher-order $l$ modes, leading to a modest reduction in the OAM bandwidth even though the pump-to-collection waist ratio remains the same.


\section{Experimental Verification} 
\label{sec:experiment}

To experimentally validate our theoretical framework, we employ a cold-$^{87}\mathrm{Rb}$ biphoton source based on SFWM in a double-$\Lambda$ atomic configuration. The experimental setup is shown in Fig.~\ref{fig:10}, while the atomic level scheme is identical to that used in the preceding theoretical analysis, as illustrated in Fig.~\ref{fig:1}. A cold $^{87}\mathrm{Rb}$ ensemble is prepared in a magneto-optical trap and optically pumped into the $|5S_{1/2},F=1\rangle$ ground state. Biphotons are generated through backward SFWM driven by two counterpropagating $\sigma^+$-polarized fields. The driving field is detuned by $\Delta_d=10\Gamma$ from the $|5S_{1/2},F=1\rangle\rightarrow|5P_{3/2},F=2\rangle$ transition, while the coupling field is resonant with the $|5S_{1/2},F=2\rangle\rightarrow|5P_{1/2},F=2\rangle$ transition. Except for the coupling waist $w_c=155~\mu\mathrm{m}$, the remaining parameters are set to the reference values introduced in Sec.~\ref{sec:numerical_results}. Further details of the experimental timing sequence can be found in our previous work~\cite{My1}. An electrically controlled q-plate \cite{QP1,QP2} is inserted in the coupling beam path to generate a coupling field with nonzero OAM. Its retardance can be tuned electrically, allowing the OAM conversion to be effectively switched on or off.

\FigTen

The Stokes and anti-Stokes photons are collected in opposite directions, forming the backward-SFWM geometry considered throughout the numerical analysis. Their collection axes are offset from the corresponding pump beams by $1.7^\circ$ to suppress residual driving- and coupling-field leakage. The theoretical calculations assume coaxial pump and collection modes while retaining the longitudinal phase mismatch associated with this angular offset. A more comprehensive numerical model confirms that explicitly including the noncollinear geometry increases the peak value of $g^{(2)}_{s,as}(\tau)$ for the fundamental LG mode $l=p=0$ by only approximately $3\%$ under the reference conditions, while the overall temporal shape remains essentially unchanged. After polarization filtering, each generated field is directed onto a spatial light modulator (SLM), where a computer-generated hologram is used to remove the azimuthal phase of the selected OAM component. A selected diffraction order in each detection channel is coupled into an etalon that acts as a Gaussian spatial-mode filter following spiral-phase projection. The transmitted photons are subsequently detected by single-photon counting modules, and their arrival-time differences are recorded to construct the time-resolved coincidence histogram.

\FigEleven

The experimental quantity plotted in Fig.~\ref{fig:11} is the number of coincidence counts recorded in each delay-time bin, rather than the normalized second-order cross-correlation function $g_{s,as}^{(2)}(\tau)$. For direct comparison with the measurements, the theoretical correlation functions are converted to the corresponding detected coincidence counts. The conversion procedure follows Ref.~\cite{Lab2}, with the effective collection efficiencies determined from the measured single-photon count rates and the theoretically calculated generation rates. The detection model includes the spiral-phase projection discussed above and the residual detection background, including pump leakage and detector dark counts, as detailed in Appendix~\ref{app:leakage}. Such uncorrelated background contributes to the coincidence baseline and reduces the observed correlation contrast. The theoretical curves therefore represent detected coincidence histograms rather than the ideal mode-resolved correlations considered in the preceding numerical sections. The acquisition time ranges from $7.5$ to $150$~min depending on the detected coincidence rate. The acquisition time for each data set is specified in the corresponding figure caption.

We first examine the OAM dependence under the conditions described above. Figures~\ref{fig:11}(a)--\ref{fig:11}(e) compare the measured and calculated coincidence counts for five Stokes OAM projections, $l_s=0,\pm1,\pm2$, with the anti-Stokes projection selected according to the expected OAM correlations in backward SFWM. As $|l_s|$ increases, the temporal correlation becomes progressively broader and extends to longer delay times. These trends are consistent with the mode-dependent effective coupling and coherent radial-mode contributions discussed in the numerical analysis. After accounting for the different acquisition times and experimental backgrounds, the calculated curves reproduce the main temporal features and coincidence levels observed for these modes.

As a second test, we modify the transverse coupling geometry by increasing the coupling beam waist $w_c$ from $155~\mu\mathrm{m}$ to $310~\mu\mathrm{m}$. During this adjustment, the peak coupling Rabi frequency is kept constant; consequently, doubling the Gaussian beam waist corresponds to a fourfold increase in the total coupling-beam power. Figures~\ref{fig:11}(f)--\ref{fig:11}(h) show the measured coincidence counts for $l_s=0,\pm1$. The theoretical calculations reproduce the coincidence levels and peak heights, together with the temporal envelopes observed for the broader coupling field. The finer oscillatory structure predicted by the theory is not clearly resolved in the experimental traces, possibly due to experimental fluctuations and finite temporal resolution not fully captured by the model. Nevertheless, the dominant correlation strength and temporal behavior remain in good quantitative agreement with the theoretical predictions. This measurement therefore provides a direct test of the spatially dependent coupling and propagation described by the 3D model.

Finally, we test the theory with a nonzero-OAM coupling field by activating the electrically controlled q-plate and preparing the coupling field with $l_c=-1$. The OAM-selection rule then shifts the allowed biphoton OAM correlations away from those of the Gaussian-coupling configuration. Within the measured subspace, the theory predicts correlations in the channels $(l_s,l_{as})=(1,0)$ and $(0,-1)$, whereas the Gaussian channel $(0,0)$ is forbidden by the corresponding OAM-selection condition. The measured coincidence counts for the two allowed channels are shown in Figs.~\ref{fig:11}(i) and \ref{fig:11}(j). The calculations capture the overall coincidence level and the dominant temporal envelope of both channels, although differences remain in the detailed short-time structure and the predicted oscillatory behavior. No discernible biphoton correlation is observed in the forbidden $(0,0)$ channel. These observations provide further experimental support for the mode-coupling structure predicted by the 3D theory.

Taken together, these three qualitatively different tests, including variation of the detected OAM mode, modification of the transverse coupling profile, and introduction of nonzero coupling-field OAM, support the validity of the multimode open-system model over the experimentally accessible parameter range. Although only a subset of the full numerical parameter space is tested experimentally, the model consistently captures the dominant mode-dependent trends, the coincidence magnitudes, and the overall temporal envelopes without introducing mode-dependent fitting parameters.


\section{Conclusion}

We have developed a 3D multimode open-system quantum framework for structured biphoton generation through SFWM in atomic ensembles. By combining the HLEs with 3D Maxwell--Schr\"odinger equations and an LG-mode expansion, the framework connects transverse multimode propagation and atomic quantum noise with absolute mode-resolved generation rates, paired and unpaired photon contributions, and temporal correlations within a single microscopic description.

Our results identify distinct roles of the two pump fields in spatial-mode engineering. The transverse driving-field profile primarily determines the OAM bandwidth, whereas the spatial extent of the coupling field governs photon-pair preservation in higher-order modes through EIT. The radial degree of freedom connects intrinsic LG-mode distributions to experimentally detected OAM spectra and temporal correlations. We further identify mode-dependent Gouy-phase effects that contribute to pairing differences between forward and backward SFWM, together with an approximate transverse scale invariance that breaks down when diffraction becomes appreciable. Comparison with the conventional 1D model establishes the regimes in which effective Rabi-frequency rescaling remains valid and those requiring full transverse propagation.

The theory is experimentally validated using backward SFWM in a cold $^{87}$Rb ensemble. Across three distinct configurations involving different OAM projections, coupling waists, and coupling-field OAM, the calculations reproduce the dominant coincidence levels, temporal envelopes, and OAM-channel selection without mode-dependent fitting parameters.

By establishing a quantitative connection between spatial-mode engineering, microscopic atomic dynamics, and quantum correlation quality, this framework provides a predictive route toward the design of narrowband multimode quantum light sources and spatially structured atom--photon interfaces.


\section*{ACKNOWLEDGMENTS}

This work was supported by the National Science and Technology Council of Taiwan under Grant Nos. 115-2119-M-007-004 and 115-2112-M-006-001. Support also came from the Center for Quantum Science and Technology (CQST) through the Higher Education Sprout Project of the Ministry of Education (MOE), Taiwan.


\section*{DATA AVAILABILITY}

The data that support the findings of this article are not publicly available but are available from the corresponding author upon reasonable request.


\appendix

\section{Laguerre--Gaussian Modes}
\label{app:LGmode}

The LG modes form a complete orthonormal set of solutions to the paraxial wave equation and provide a natural basis for structured photons carrying OAM \cite{LGmode1}. In cylindrical coordinates, the normalized LG mode is given by
\begin{align}
	u_{p,l}(r, \phi, z) =& \frac{C^l_p}{w(z)} \left( \frac{\sqrt{2}r}{w(z)} \right)^{|l|} \mathcal{L}_p^{|l|}\left( \frac{2r^2}{w^2(z)} \right)  \\
	&\exp\left( -\frac{r^2}{w^2(z)} +i\frac{kr^2}{2R(z)} - i\psi(z)+il\phi\right), \notag
\end{align}
where $p$ and $l$ denote the radial and azimuthal (topological) mode indices, respectively, and $\mathcal{L}_p^{|l|}(x)$ denotes the associated Laguerre polynomial. The beam parameters describing its propagation are given by
\begin{align}
	C^l_p &= \sqrt{\frac{2p!}{\pi(p + |l|)!}}, \\
	z_R &= \frac{\pi w_0^2}{\lambda}, \\
	w(z) &= w_0 \sqrt{1 + \left(\frac{z}{z_R}\right)^2}, \\
	R(z) &= z \left[ 1 + \left(\frac{z_R}{z}\right)^2 \right], \\
	\psi(z) &= (2p + |l| + 1) \arctan\left(\frac{z}{z_R}\right).
\end{align}
Here, $C^l_p$ is the normalization constant, $w_0$ is the beam waist radius at $z=0$, $\lambda$ is the wavelength in the medium, and $z_R$ denotes the Rayleigh range. The beam waist is located at the center of the atomic ensemble ($z=L/2$ in the main text), while the longitudinal coordinate in this appendix is defined relative to the beam waist. The parameters $w(z)$ and $R(z)$ describe the longitudinal evolution of the beam radius and the radius of curvature of the wavefront, respectively, while $\psi(z)$ represents the mode-dependent Gouy phase shift. At any fixed longitudinal position, the LG modes form a complete orthonormal basis in the transverse plane, satisfying
\begin{align}
	\iint_{-\infty}^{\infty} u^*_{p',l'}(\mathbf{r}_\bot, z) u_{p,l}(\mathbf{r}_\bot, z) d^2\mathbf{r}_\bot = \delta_{p,p'} \delta_{l,l'}, \label{LG_orthnormal}
\end{align}
where $\mathbf{r}_\bot = (r, \phi)$ denotes the transverse coordinates.


\section{Commutation Relations and Langevin-Noise Correlations}
\label{app:CR}

Using the orthonormality of the LG modes, the commutation relations for $\tilde{c}$ can be derived from those of the original field operators $\tilde{a}$, yielding
\begin{align}
	[\tilde{a}(\mathbf{r}_\bot, z, \omega), \tilde{a}^\dagger(\mathbf{r}_\bot', z, \omega')] &=\frac{L}{2\pi c} \delta(\mathbf{r}_\bot-\mathbf{r}_\bot')\delta(\omega + \omega'), \\
	\Rightarrow [\tilde{c}_{n}(z, \omega), \tilde{c}_{n'}^\dagger(z, \omega')] &=\frac{L}{2\pi c} \delta_{n,n'}\delta(\omega + \omega').
\end{align}
Here, $L$ denotes the length of the atomic ensemble. Projecting the Langevin correlation functions onto the same LG basis gives
\begin{align}
	\langle \tilde{F}^\dagger_{ij} (\mathbf{r},\omega) \tilde{F}_{i'j'} &(\mathbf{r}' ,\omega') \rangle \notag\\
	=\frac{V}{2\pi N}&D_{ji,i'j'}(\mathbf{r},\omega) \delta(\mathbf{r}-\mathbf{r}')\delta(\omega + \omega'), \\
	\Rightarrow \langle \tilde{f}^\dagger_{ij,n} (z,\omega) \tilde{f}_{i'j',n'} &(z',\omega') \rangle \notag\\
	= \frac{V}{2\pi N}& \iint d^2\mathbf{r}_\bot D_{ji,i'j'}(\mathbf{r},\omega) u_n(\mathbf{r}) u^*_{n'}(\mathbf{r}) \notag \\
	&\delta(z-z') \delta(\omega + \omega').
\end{align}
Here, $D_{ji,i'j'}(\mathbf{r},\omega)$ denotes the diffusion coefficient, determined by the generalized Einstein relation \cite{HLE1}.


\section{Generation of Spectrally Distinct Noise Components}
\label{app:noise}

The conventional SFWM excitation pathway considered in the main text is schematically illustrated in Fig.~\ref{fig:1}. Under ideal operating conditions, the atomic population is initially prepared predominantly in the $|5S_{1/2},F=1\rangle$ ground state through optical pumping. A driving photon excites the atom to the $|5P_{3/2},F=2\rangle$ state, followed by spontaneous emission of a Stokes photon into the $|5S_{1/2},F=2\rangle$ ground state. The coupling field subsequently transfers the atomic excitation to the $|5P_{1/2},F=2\rangle$ state, from which the emission of an anti-Stokes photon returns the atom to $|5S_{1/2},F=1\rangle$. The temporal and quantum correlations between the Stokes and anti-Stokes photons originate from the coherence maintained throughout the Raman process.

In a realistic atomic ensemble, however, ground-state decoherence can disrupt this coherent evolution. After Stokes emission, part of the atomic population temporarily resides in the $F=2$ ground state. If the ground-state coherence is lost before the correlated anti-Stokes emission is completed, the phase relation associated with the original biphoton pair is degraded, while a residual population can remain in $F=2$. This population may subsequently participate in an additional Raman excitation cycle. One such pathway is illustrated in Fig.~\ref{fig:c1}. Although the sequence involves the same atomic manifolds as the desired SFWM process, it is initiated from an incoherent ground-state population and therefore does not retain the original Stokes--anti-Stokes pair correlation.

\FigCOne

The HLE calculation shows that this additional pathway gives rise to a near-resonant Stokes noise component together with an anti-Stokes component spectrally separated from the principal biphoton resonance. The generation rate of this noise channel increases strongly with the driving Rabi frequency over the range investigated. Physically, a stronger driving field enhances the excitation and Raman-scattering probability associated with the residual ground-state population, thereby increasing the rate of photon generation through this incoherent pathway. Because the population involved in this cycle is relatively small and, more importantly, the ground-state coherence has already been lost, the resulting photons contain a substantially larger uncorrelated contribution than the desired SFWM biphotons.

This noise channel directly affects the mode-resolved pairing ratios of both photon fields. For the Stokes field, increasing $\Omega_d$ enhances the uncorrelated Stokes contribution and therefore reduces $r_{s}^{(n)}$. For the anti-Stokes field, the off-resonant noise component becomes particularly relevant when the coupling field is strengthened. Increasing $\Omega_c$ broadens the EIT-assisted transmission window and can allow more of the off-resonant anti-Stokes noise spectrum to propagate through the atomic medium instead of being absorbed. The unpaired anti-Stokes contribution can therefore increase faster than the correlated biphoton contribution, leading to the weak reduction of $r_{as}^{(n)}$ discussed in the main text.

\section{Independently Measured Detection-Background Fractions}
\label{app:leakage}

To account for the uncorrelated background in the coincidence measurements, the residual detection background in the Stokes and anti-Stokes detection channels was independently measured for each experimental configuration. The background was measured with the anti-Helmholtz coils of the magneto-optical trap switched off, allowing the atomic ensemble to disperse and suppressing biphoton generation. The remaining counts, including residual pump leakage and detector dark counts, were treated as the uncorrelated detection background. The background fraction is defined as
\begin{equation}
	\eta_{\mu}^{\mathrm{bg}} = \frac{R_{\mu}^{\mathrm{bg}}}{R_{\mu}^{\mathrm{tot}}},
\end{equation}
where $\mu\in\{s,as\}$, $R_{\mu}^{\mathrm{bg}}$ is the measured background count rate, including residual pump leakage and detector dark counts, and $R_{\mu}^{\mathrm{tot}}$ is the total single-photon count rate. The measured fractions, listed in Table~\ref{tab:leakage}, are incorporated into the theoretical coincidence calculations in Fig.~\ref{fig:11} without additional fitting.

\begin{table}[t]
	\caption{Independently measured detection-background fractions in the Stokes and anti-Stokes detection channels for the ten experimental configurations in Fig.~\ref{fig:11}.}
	\label{tab:leakage}
	\begin{ruledtabular}
		\begin{tabular}{ccc}
			Fig.~\ref{fig:11} & $\eta_s^{\mathrm{bg}}$ (\%)
			& $\eta_{as}^{\mathrm{bg}}$ (\%) \\
			\hline
			(a) & 1.6\% & 1.4\% \\
			(b) & 4.0\% & 12.2\% \\
			(c) & 4.9\% & 23.8\% \\
			(d) & 13.3\% & 58.3\% \\
			(e) & 21.4\% & 39.8\% \\
			(f) & 2.1\% & 13.9\% \\
			(g) & 12.6\% & 82.4\% \\
			(h) & 6.4\% & 59.1\% \\
			(i) & 7.8\% & 10.1\% \\
			(j) & 1.6\% & 45.1\% \\
		\end{tabular}
	\end{ruledtabular}
\end{table}


\bibliography{ref_v4}






\end{document}